\documentclass[manuscript,screen,acmtog,nonacm]{acmart}

\AtBeginDocument{%
  }

\setcopyright{none}
\acmDOI{}
\usepackage{xcolor}
\usepackage{bm}
\usepackage{amsmath}
\usepackage{wrapfig}
\usepackage{algorithm}
\usepackage{algpseudocode}
\usepackage{url}
\usepackage{multirow}
\allowdisplaybreaks

\AtEndPreamble{\hypersetup{hidelinks}}

\begin{document}

\title[Generative Co-Design for Soft-Body Locomotion]{Generative Co-Design for Soft-Body Locomotion}

\author{Qiuan Yang}
\email{yqa25@mails.tsinghua.edu.cn}
\orcid{0009-0005-7580-3160}
\affiliation{%
  \institution{Tsinghua University}
  \city{Beijing}
  \country{China}}
\affiliation{%
  \institution{Shanghai Qi Zhi Institute}
  \city{Beijing}
  \country{China}}

\author{Changyu Hu}
\email{hucy24@mails.tsinghua.edu.cn}
\affiliation{%
  \institution{Tsinghua University}
  \city{Beijing}
  \country{China}}

\author{Yanke Qu}
\email{quyk24@mails.tsinghua.edu.cn}
\orcid{0009-0009-0859-6607}
\affiliation{%
  \institution{Shanghai Qi Zhi Institute}
  \city{Beijing}
  \country{China}}
\affiliation{%
  \institution{Tsinghua University}
  \city{Beijing}
  \country{China}}

\author{Kangbo Lyu}
\email{lkb23@mails.tsinghua.edu.cn}
\orcid{0009-0001-7995-184X}
\affiliation{%
  \institution{Shanghai Qi Zhi Institute}
  \city{Beijing}
  \country{China}}
\affiliation{%
  \institution{Tsinghua University}
  \city{Beijing}
  \country{China}}

\author{Tao Du}
\email{taodu@tsinghua.edu.cn}
\orcid{0000-0001-7337-7667}
\affiliation{%
  \institution{Tsinghua University}
  \city{Beijing}
  \country{China}}
\affiliation{%
  \institution{Shanghai Qi Zhi Institute}
  \city{Beijing}
  \country{China}}

\renewcommand{\shortauthors}{Yang et al.}

\begin{abstract}

Nature demonstrates that diverse body shapes enable effective locomotion across a wide range of environments. Inspired by this observation, we aim to co-design diverse and effective soft robots by jointly generating their shapes and motions. Existing 3D shape-design approaches generally follow two paradigms: data-driven generative methods, which typically prioritize visual fidelity over physical functionality, and optimization-based methods, which are computationally expensive and often yield limited shape diversity.
To address these limitations, we develop a generative co-design framework. Our framework consists of three key components: representation design, dataset construction, and generative modeling. First, we introduce a compact 2-complex-based shape representation that supports diverse topologies, together with two complementary action spaces: displacement modes for efficient motion data collection and affine transformations for robust motion representation and generation. Using these representations, we construct a dataset of 90K shape–motion pairs covering straight and turning locomotion tasks. We then train a performance-conditioned autoregressive model to generate structured 2-complex shapes and a shape-conditioned flow-matching model to generate high-dimensional periodic motions. The resulting motion primitives can be composed by a high-level planner for more complex navigation tasks.
Experiments show that our 2-complex representation enables up to \(34\times\) faster inference than implicit and voxel-based alternatives. Building on this representation, our joint shape–motion model rapidly generates diverse and effective designs and supports interactive exploration with real-time feedback. These designs can accomplish complex tasks such as point tracking and maze navigation. We further demonstrate the practical design utility of our framework by fabricating articulated robots that qualitatively reproduce the generated locomotion behaviors.

\end{abstract}


\begin{teaserfigure}
\includegraphics[width=\textwidth]{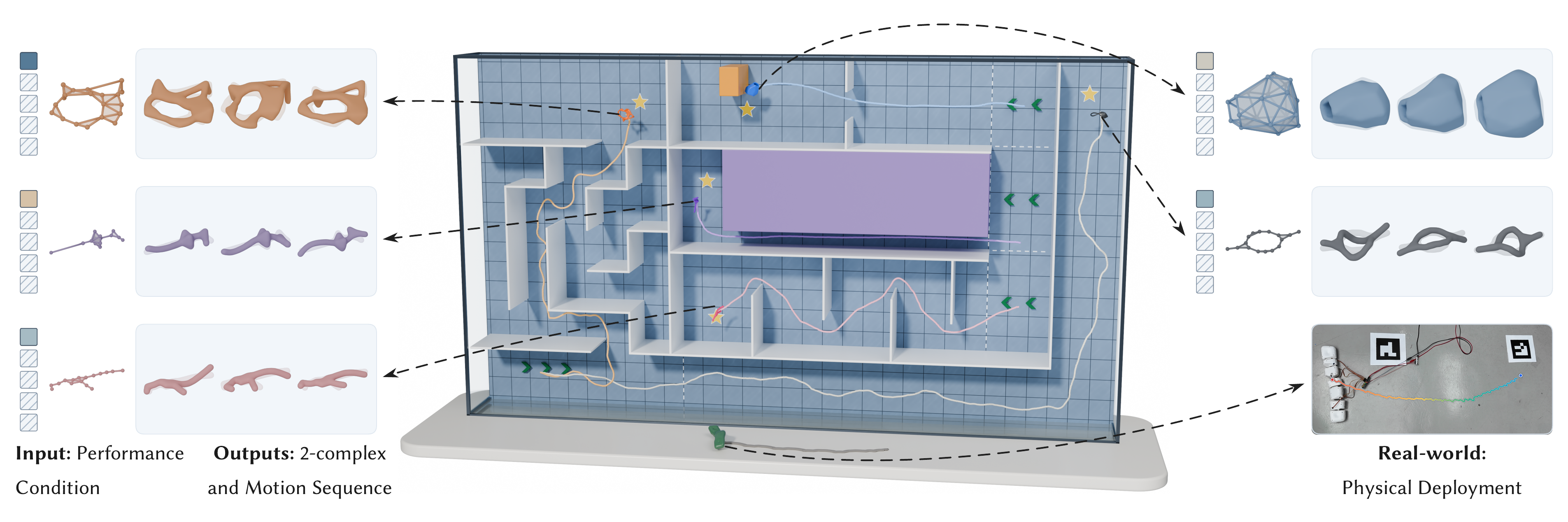}
\caption{\textbf{Generative co-design for underwater and terrestrial locomotion.} Conditioned on different forward-locomotion performance levels (with turning performance masked), our framework generates five underwater robots and one terrestrial robot. The shapes are represented as 2-complexes, and three keyframes of each motion are shown. Each underwater robot travels from the green starting arrow to the yellow star along a track with distinct requirements. The terrestrial robot crawls in a straight line, and we further design physical robotic structures that reproduce the generated crawling behavior.}
\label{fig:teaser}
\end{teaserfigure}

\maketitle

\section{Introduction}\label{sec:intro}

Soft robots enable safe, adaptive, and efficient locomotion in complex environments, with applications in terrestrial and underwater exploration, environmental monitoring, and search and rescue \cite{hawkes2017soft,katzschmann2018exploration}. Designing effective soft robots for locomotion requires jointly determining shape and motion. This co-design problem can generally be divided into two components: shape design and motion design. A widely adopted approach in rigid-robot co-design is to \emph{optimize} shape and control separately. Shape is typically designed via graph-grammar-based search, reinforcement learning (RL), or evolutionary optimization, while controllers are optimized using methods such as model predictive control (MPC), RL, or covariance matrix adaptation evolution strategy (CMA-ES) \cite{zhao2020robogrammar, jeon2025loki, lu2025bodygen}. Extending such co-optimization frameworks to soft robots introduces two additional challenges. First, compared with rigid robots, soft bodies exhibit substantially higher geometric degrees of freedom, requiring a compact and structured representation of shape. Existing methods typically adopt sparse voxels or point clouds to represent such high-dimensional shapes \cite{ma2021diffaqua,wang2023diffusebot}. Second, environmental interactions involving soft bodies, such as fluid--structure interaction and frictional ground contact, are computationally expensive and can exhibit highly nonlinear or chaotic dynamics, making optimization-based co-design difficult to scale. Common approaches rely on simplified fluid models or the material point method (MPM) for efficient simulation \cite{ma2021diffaqua, wang2023diffusebot, bhatia2021evolution}.

To address these challenges, we propose a generative co-design framework for joint shape and motion design of soft robots. 
Our key observation is that locomotion depends primarily on large-scale geometric and topological features rather than fine surface details (Sec.~\ref{sec:shape-rep}). We therefore represent each shape using a compact 2-complex---composed of isolated vertices, line segments (not necessarily belonging to any triangle), and triangular faces---as a structural backbone that captures large-scale geometry. Smooth outer surfaces are then generated by geometric primitives (spheres, cylinders, and slabs) constructed from this backbone, avoiding wasted degrees of freedom on fine-scale surface details. Meanwhile, maintaining a diverse set of candidate shapes is important for adapting to different downstream tasks. Our 2-complex backbone facilitates shape diversity by explicitly encoding rich topological structures like varying genus, which can only be represented implicitly by voxels or point clouds.
For freeform shapes, large-scale motion data collection requires efficient optimization due to the lack of off-the-shelf datasets, while motion generation demands a robust representation that preserves locomotion performance. To balance data-collection efficiency and generation robustness, we introduce two complementary action spaces: a low-dimensional displacement-mode space for efficient data collection and an affine-transformation space aligned with the 2-complex structure for robust motion generation. 
Building on these representations, we develop an autoregressive shape generator and a shape-conditioned flow-matching motion generator, enabling the generation of diverse shapes together with compatible, task-effective motions. The resulting motion primitives can further be combined with high-level planning to achieve complex navigation behaviors.

We evaluate our method in both swimming and crawling settings, with straight-line and turning tasks for each. Our 2-complex representation achieves up to $34\times$ faster inference and $11\times$ faster post-processing than general 3D generative representations. Our two complementary motion spaces provide stable and effective control representations, improving locomotion reward by up to $14.6\times$ over a muscle-fiber-based motion space.
Experiments show that our generative co-design framework can rapidly produce effective shape-motion candidates with a model inference time of approximately one second, reducing the nearly 30-minute control optimization process used in prior work \cite{wang2023softzoo}. The generated candidates achieve up to $2.4\times$ higher straight-line swimming reward than shapes from general 3D generative models after CMA-ES control optimization, with swimming speeds exceeding 0.3 body lengths per second.

At the application level, our framework supports interactive design: users can edit 2-complex shapes, automatically regenerate compatible motions, and evaluate the results through real-time simulation. Experiments show that the regenerated motions outperform random controls and reach up to 91.3\% of the optimized motion speed, demonstrating that our motion generator generalizes to edited shapes. Further evaluation shows that the generated motion primitives can be combined with high-level planning to accomplish complex maze-navigation tasks.
Finally, articulated rigid-body robots inspired by our generated terrestrial designs exhibit effective real-world locomotion, suggesting that the generated shape-motion pairs provide useful design guidance. Code and data will be released upon acceptance.

Our contributions are fourfold:
\begin{itemize}
    \item We introduce a compact 2-complex-based shape representation and two complementary action spaces, enabling efficient motion optimization, robust generation, and simulation of diverse soft-body shapes.
    \item We construct a large-scale dataset of 90K shape-motion pairs covering diverse soft-robot locomotion behaviors in underwater and terrestrial environments.
    \item We propose a generative framework combining autoregressive shape generation with shape-conditioned flow-matching motion generation, enabling efficient co-design conditioned on task performance across diverse locomotion tasks.
    \item We demonstrate interactive shape-motion design with real-time simulation, closed-loop navigation through generated motion primitives and heuristic planning, and physical fabrication guided by generated designs.
\end{itemize}

\section{Related Work}\label{sec:related}

\paragraph{Shape Representation for 3D Generation}
Existing 3D generative methods build on a variety of shape representations.
Mesh-based representations~\cite{nash2020polygen, siddiqui2024meshgpt, tang2024edgerunner, chen2024meshanything, chen2025meshanything, lei2025armesh, wang2026nexus, wang2026face} provide high geometric fidelity, but may not always guarantee watertight or manifold surfaces. Besides, they offer limited explicit control over topology, which can make them less suitable for structured design tasks.
Voxel-based representations~\cite{xiang2025structured} and implicit representations such as signed distance fields ~\cite{li2025triposg, zhao2025hunyuan3d, zhao2026lato, xu2026meshweaver} enable continuous surface modeling but require mesh extraction~\cite{shen2023flexible} and additional processing to obtain simulation-ready structures.
These representations often have excessive degrees of freedom for locomotion tasks, resulting in substantial computational overhead.

More structured representations, such as parametric CAD models and boundary representations (B-rep), explicitly encode topology and provide a compact representation of geometry \cite{xu2024brepgen, guo2025brepgiff, lee2025brepdiff, u2025autobrep}. However, they typically construct shapes from parameterized primitives and predefined operations, such as Boolean operations, filleting, and mirroring, which can limit geometric expressiveness and make them less suited to modeling diverse free-form soft-robot shapes.
Alternative representations, such as hypergraphs \cite{gailhard2025hygene, gailhard202FAHNES} and point-cloud-based medial axes \cite{petrov2024gem3d,guo2024medial}, provide more compact and low-dimensional abstractions. However, recovering sufficiently detailed geometry from these abstractions can still require a large number of parameters. For example, GEM3D represents the medial structure with 2,048 points and associates each point with a neural envelope to reconstruct the surface, resulting in a relatively high-dimensional geometric parameterization despite the compact underlying abstraction.
To overcome these limitations, we introduce a lightweight 2-complex–based representation that explicitly captures topology, supports diverse free-form geometries with few degrees of freedom, and directly produces simulation-ready designs.

\paragraph{Soft Body Control}
Controlling soft bodies is inherently challenging due to their high-dimensional deformation spaces and nonlinear material behaviors. Widely adopted strategies include tendon-driven \cite{tan2012soft,liu2022fishgym,wang2023diffusebot}, skeleton-based \cite{liu2013simulation,tan2011articulated,li2024freeform}, and cage-based control methods \cite{benchekroun2024actuators}. However, their control parameterization typically depends on the underlying shape, making unified control across diverse geometries difficult.
To enable shape-independent control and further reduce the dimensionality of control and optimization, eigenmode-based methods \cite{cui2018eigenfluids,benchekroun2024actuators} represent soft-body deformation using a small set of dominant modes. A key limitation is that the computed modes can be highly sensitive to small changes in geometric discretization, such as tetrahedralization, resulting in unstable motion representations across generated shapes.
We therefore adopt two complementary action spaces: displacement modes for efficient control optimization and affine transformations for robust motion generation aligned with the 2-complex structure.

\paragraph{Soft Robotic Co-design}
Soft robotic co-design aims to jointly explore shape and control spaces to achieve task-specific behaviors. Early approaches primarily relied on evolutionary strategies \cite{hiller2011automatic, cheney2014unshackling, cheney2014evolved, corucci2018evolving}, which naturally support topology variation and flexible design spaces. Despite this flexibility, these methods are often computationally expensive.
To improve optimization efficiency, more recent methods leverage differentiable simulators \cite{hu2019chainqueen, spielberg2023advanced, wang2023softzoo, spielberg2019learning}, enabling gradient-based optimization of shape and control. Generative models have also been combined with optimization-based inference to further improve design diversity and search efficiency \cite{wang2023diffusebot}. However, differentiable approaches remain challenging for fluid–structure interaction systems and contact-rich interaction, which are inherently chaotic and highly sensitive to initial conditions \cite{le2024computational}.
RL-based co-design methods provide a more flexible framework for adapting to complex and potentially non-stationary environments \cite{zhao2020robogrammar, gupta2021embodied, li2024generating, jeon2025convergent, lu2025bodygen}. Nevertheless, extending these approaches to soft robots with complex environmental interactions typically requires extensive simulation-driven optimization, leading to substantially higher design-time evaluation costs. To avoid repeatedly performing such costly optimization for each new design, we formulate soft robotic co-design as a fully generative problem, learning to directly generate diverse and functionally effective shape--motion pairs.

\section{Framework Overview}
\begin{figure*}[htb]
  \centering
  \includegraphics[width=\linewidth]{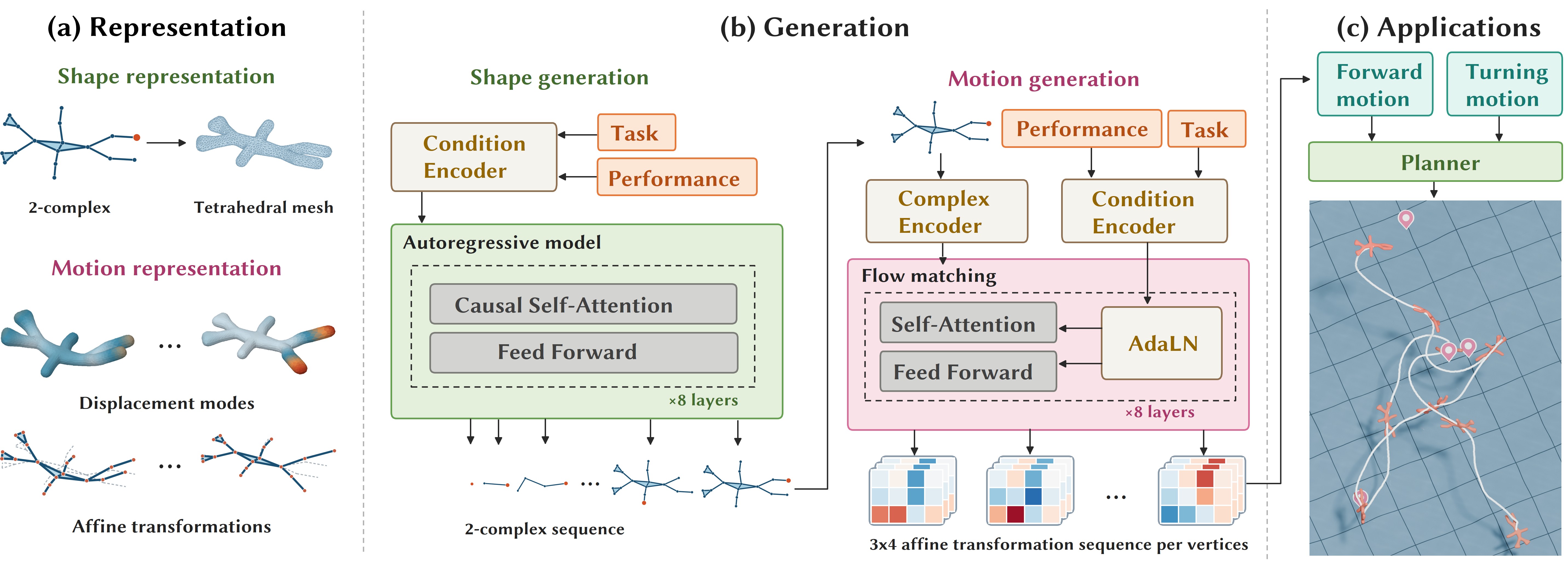}
  \caption{\textbf{Framework Overview.} The full framework consists of three stages: representation, generation, and application. Left: we use 2-complexes as the shape representation, together with two motion representations—displacement modes and affine transformations—for data generation and learning. Middle: the generation stage includes autoregressive 2-complex shape generation and shape-conditioned affine-transformation generation based on flow matching. Right: the generated motion primitives are further used for more complex navigation tasks.
}
  \label{fig:method}
\end{figure*}

Our goal is to rapidly explore diverse soft-body shapes and their corresponding locomotion controls using generative models. Figure~\ref{fig:method} provides an overview of our framework, which begins with compact representations for both shape and motion. We represent each shape as a 2-complex and describe its motion using two complementary action spaces. For efficient dataset construction, a low-dimensional, shape-independent displacement-mode space is used to optimize high-performing periodic motions. For generative modeling, these motions are converted into affine transformations defined on the vertices of the 2-complex, providing a shape-aligned representation suitable for learning. Together, the two action spaces enable efficient large-scale data acquisition and robust learning of shape--motion relationships.

We build a large shape--motion dataset from publicly available 3D meshes, including Objaverse-XL \cite{deitke2023objaverse}, Thingi10K \cite{zhou2016thingi10k}, and Toys4K \cite{stojanov2021using}. These meshes are converted into simulation-ready tetrahedral meshes. The resulting meshes are then used to optimize motion primitives for straight-line locomotion and turning with CMA-ES.
For generation, we factorize the joint distribution into a shape distribution and a shape-conditioned motion distribution. 
We use different generative models for shapes and motions to match their distinct data structures. A 2-complex combines discrete topology with continuous vertex geometry, making autoregressive modeling well suited for capturing its structured dependencies. In contrast, affine motion trajectories lie in a high-dimensional continuous spatiotemporal space and can exhibit multimodal behaviors. We therefore use flow matching for motion generation, conditioned on a structure-aware encoder of the 2-complex.
At the application level, we combine the generated motion primitives with high-level planning to achieve 3D point tracking, and further use this framework to solve more complex navigation tasks.

\section{2-Complex Shape Representation and Control}
\label{sec: rep}

In this section, we introduce the 2-complex-based shape representation and its corresponding two complementary action spaces.

\subsection{2-Complex Shape Representation}

Tree- and graph-based joint structures are widely used as compact representations for rigid-body systems \cite{zhao2020robogrammar,lu2025bodygen,jeon2025loki}. However, such one-dimensional structures are insufficient to capture complex volumetric deformations and surface interactions with the environment. This limitation is particularly evident in soft swimmers, where propulsion relies on distributed fluid forces acting across deformable surfaces. Many marine organisms exploit diverse geometric structures for propulsion, including the broad pectoral fins of rays, elongated bodies of eels, and bell-shaped bodies of jellyfish. Motivated by these biological characteristics, we propose a shape representation based on simplicial complexes. While trees and graphs can be viewed as 1-complexes composed of vertices (0-simplices) and edges (1-simplices), we further incorporate triangles (2-simplices) to construct higher-dimensional 2-complex structures capable of representing surface-based shapes.

\begin{figure}[!htbp]
  \centering
  \includegraphics[width=\linewidth]{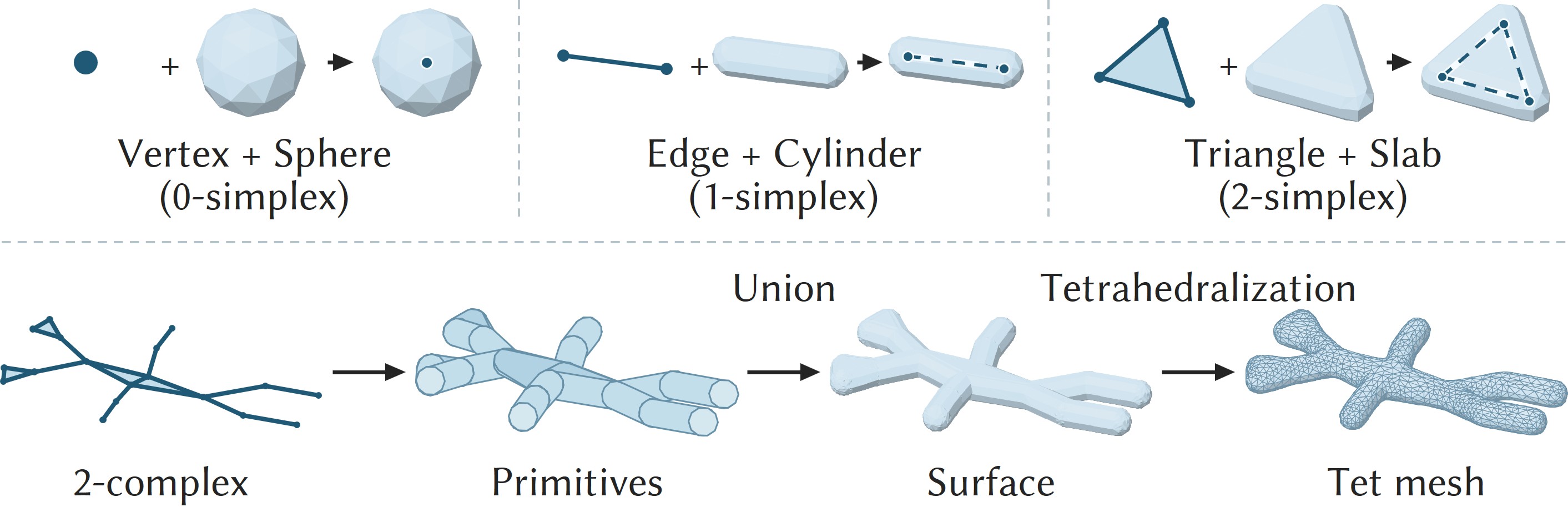}
  \caption{A geometric primitive is assigned to each simplex type. The resulting primitives are combined through a union operation and tetrahedralized to produce a simulation-ready mesh.}
  \label{fig:primitive}
\end{figure}

A 2-complex can be represented as $\bm{X}=\bm{X}^0\cup\bm{X}^1\cup\bm{X}^2$, where $\bm{X}^n=\cup_{\alpha} e_{\alpha}^n$ is the union of n-th simplices. To convert a 2-complex into a simulation-ready tetrahedral mesh, we attach a geometric primitive to each simplex type. Specifically, we associate a sphere with a 0-simplex, a cylinder with a 1-simplex, and a slab-like primitive with a 2-simplex.
We initialize these primitives using fixed reference surface meshes and project their surface vertices onto the corresponding simplices to determine vertex normal directions. The geometry of each primitive is then controlled by adjusting vertex offsets along these normals.
Finally, all primitives are merged through union operations and tetrahedralized to produce the volumetric mesh. 
Fig. \ref{fig:primitive} illustrates the process from 2-complex to tetrahedral mesh.
For simplicity, all primitive parameters, such as the radius of the sphere, are fixed in this work.

\subsection{2-Complex Control}
Control optimization for soft bodies remains challenging due to the high degrees of freedom and the varying control dimensionality across different shapes. To address these issues, we adopt a reduced deformable model that provides a unified low-dimensional control space shared across different shapes. We extract a set of displacement modes corresponding to the minimal elastic energy \cite{sifakis2012fem}. 
This is formulated as solving a generalized eigenvalue problem 
\begin{equation}
\bm{K}\bm{u}_i = \lambda_i\bm{M}\bm{u}_i,
\end{equation}
where $\bm{K}$ is the stiffness matrix, $\bm{M}$ the mass matrix, and $\lambda_i, \bm{u}_i$ the generalized eigenvalue and eigenvector. In this work, we adopt Neo-Hookean elastic model. We construct a sinusoidal open-loop control signal with $D$ modes with the smallest eigenvalues and $S$ waves as
\begin{equation}
\bm{u}_t 
= \sum_{i=1}^{D}\alpha_i(t)\bm{u}_i
= \sum_{i=1}^{D}\sum_{j=1}^{S} \left(\beta_{i,j}^s\sin(j\omega t)+\beta_{i, j}^c\cos(j\omega t)\right) \bm{u}_i,
\label{eq:mode_to_displacement}
\end{equation}
where $\bm{u}_t$ is the controlled displacement at time $t$, $\beta_{i,j}^s,\ \beta_{i,j}^c$ the wave coefficients, and $\omega$ the oscillation frequency. This formulation represents periodic motions with period \(T=2\pi/\omega\). The displacement mode action space is formulated as 
\begin{equation}
\mathcal{A}_d = \Bigg\{
\beta_{i,j}^s,\ \beta_{i,j}^c,\ \omega
\ \Bigg|\ \sum_{j=1}^{S}
\sqrt{(\beta_{i,j}^s)^2+(\beta_{i,j}^c)^2}
< \sigma_i
,\ \forall i\Bigg\}.
\label{eq:dm_action_space}
\end{equation}
To account for variations in eigenmode scales across shapes and modes, we assign each mode an amplitude budget $\sigma_i = C(\lambda_0/\lambda_i)^{0.125}$, where the eigenvalues are sorted in ascending order and $C$ is a common scale factor. The sum of harmonic amplitudes for each mode is bounded by $\sigma_i$, thereby restricting higher-frequency modes to smaller deformation amplitudes.

Although displacement modes provide a compact control parameterization, they do not preserve volume and can be sensitive to geometric variations. Stochasticity in tetrahedralization and the inherent sign ambiguity of generalized eigenvectors can lead to inconsistent deformation modes and divergent fluid simulation trajectories, even under identical 2-complex geometry and control inputs. These instabilities limit their reliability for generative modeling. While this issue is manageable when simulating a fixed shape with a fixed modal basis, it becomes problematic for generative modeling, which relies on a smooth and consistent relationship between shape, motion, and locomotion performance across the training set.
To improve robustness, we project reduced-mode deformations $\bm{x}_0 + \bm{u}_t$ onto a linear blend skinning (LBS) \cite{lbs} space defined over the underlying 2-complex. This makes the resulting motion representation depend only on the 2-complex backbone, rather than on a particular tetrahedralization or eigenmode realization, thereby removing variations caused by tetrahedralization stochasticity and eigenvector sign ambiguity.

We realize this projection as follows. We treat the \(H\) vertices of the 2-complex, $\bm{X}^0=\{\bm{p}_h^0\}_{h=1}^{H},\ \bm{p}_h^0\in\mathbb{R}^3$, as LBS control handles in the rest shape. Each handle is embedded in its containing rest tetrahedron using fixed barycentric coordinates, which are reused to interpolate its deformed position $\bm{p}_h$ from the corresponding deformed tetrahedral vertices. We compute volumetric biharmonic skinning weights and retain only the four largest weights for each vertex for computational efficiency. Each tetrahedron is assigned to the handle with the largest skinning weight among its four vertices.
Following \citet{james2005skinning}, we associate an affine transformation with each handle. Let cluster \(\mathcal{T}_h\) denote the set of tetrahedra assigned to handle \(h\). For each tetrahedron \(t\in\mathcal{T}_h\), we compute its deformation gradient \(\bm{F}_t\) and extract its rotational component by SVD:
\begin{equation}
\bm{F}_t=\bm{U}_t\bm{\Sigma}_t\bm{V}_t^\top,\qquad\bm{R}_t=\bm{U}_t\operatorname{diag}\bigl(1,1,\det(\bm{U}_t\bm{V}_t^\top)\bigr)\bm{V}_t^\top.
\label{eq:tet_rotation}
\end{equation}
We then average the rotations within each cluster and project the result back onto \(SO(3)\):
\begin{equation}
\overline{\bm{R}}_h=\frac{1}{|\mathcal{T}_h|}\sum_{t\in\mathcal{T}_h}\bm{R}_t=\bm{U}_h\bm{\Sigma}_h\bm{V}_h^\top,\ \bm{R}_h=\bm{U}_h\operatorname{diag}\bigl(1,1,\det(\bm{U}_h\bm{V}_h^\top)\bigr)\bm{V}_h^\top.
\label{eq:handle_rotation}
\end{equation}
The translation is then chosen to map \(\bm{p}_h^0\) to \(\bm{p}_h\) as 
\begin{equation}
\bm{b}_h=\bm{p}_h-\bm{R}_h\bm{p}_h^0.
\label{eq:handle_translation}
\end{equation}
The projected motion is therefore represented by the per-handle rotations \(\{\bm{R}_h\}_{h=1}^{H}\) and translations \(\{\bm{b}_h\}_{h=1}^{H}\), which lie in the Affine-transformation action space $\mathcal{A}_a$ defined as
\begin{equation}
\mathcal{A}_a=\{\bm{R}_h\in \mathbb{R}^{3\times3},\ \bm{b}_h\in \mathbb{R}^3\ |\ h=1, \cdots, H \}.
\end{equation}

To avoid the SVD required for rotation extraction at runtime, we precompute the mapping from the displacement mode action space $\mathcal{A}_d$ to the affine transformation action space $\mathcal{A}_a$.
Given a specific tetrahedral mesh, after calculating the $D$ eigenvectors, we sample 512 coefficient vectors $\{\bm{\alpha}\in\mathbb{R}^D\ |\ \alpha_i\in[-1.25\sigma_i, 1.25\sigma_i],\ i=1, \cdots, D\}$, recover their full dimensional deformation, and compute the corresponding affine transformations $\bm{q}(\bm{\alpha})\in\mathcal{A}_a$ following Eqs.~\eqref{eq:tet_rotation}--\eqref{eq:handle_translation}. We then fit a quintic polynomial from $\bm{\alpha}$ to $\bm{q}(\bm{\alpha})$ denoted as $\hat{\bm{q}}(\bm{\alpha})$. In practice, within the parameter bounds, the quintic polynomial approximation achieves a relative Frobenius-norm error of 2.087\% in the affine matrices compared with SVD, while the reconstructed full-DOF deformation has an RMS error of only 0.077\% of the shape’s bounding-box diagonal, demonstrating high approximation accuracy.

At runtime, given new coefficients $\{\beta_{i,j}^s,\ \beta_{i,j}^c,\ \omega\}\in\mathcal{A}_d$, we calculate $\alpha_i=\sum_{j=1}^{S} \left(\beta_{i,j}^s\sin(j\omega t)+\beta_{i, j}^c\cos(j\omega t)\right)$, and evaluate the polynomial to obtain the target handle transformations $\hat{\bm{q}}(\bm{\alpha})$. This avoids reconstructing the target mesh and extracting rotations from individual tetrahedra at every simulation step. Note that the approximated $\hat{\bm{q}}(\bm{\alpha})$ need not be a rigid transformation; nevertheless, it remains within the affine-transformation action space.
In conclusion, the formulation of two complementary action spaces preserves the efficiency of low-dimensional control while producing physically plausible deformations. 

For active control modeling, at each control step we reconstruct the target handle transformations into a full-dimensional target shape through LBS and perform a mass-weighted rigid alignment to match its global position and orientation to the current soft body. Let $\bm q^\star$ denote the target in the affine transformation action space. We then apply the reduced PD control force
$
\bm f_{\mathrm{PD}}=k_p \bm M_{\perp}(\bm q^\star-\bm q)-k_d \bm M_{\perp}\dot{\bm q},
$
where $\bm q$ and $\dot{\bm q}$ are the reduced position and velocity, and $\bm M_{\perp}$ is the reduced mass metric with global rigid-body modes projected out. The control and elastic forces are treated implicitly in the reduced solid dynamics solve. We update the control targets at 20 Hz while running the simulation with a 5 ms time step. Since the affine transformation matrices at consecutive control steps are close, we linearly interpolate them to obtain the target at each intermediate simulation step.

\section{Dataset Preparation}
\label{sec: data}
Existing 3D datasets 
do not simultaneously guarantee watertightness, connectivity, and easy tetrahedralization. We develop a preprocessing pipeline to transform surface meshes into 2-complexes and their corresponding tetrahedral meshes. Using this pipeline, we collect 90K shape--motion pairs covering 23K distinct shapes.

\subsection{Data Cleaning}
Our data are primarily collected from Objaverse-XL \cite{deitke2023objaverse}, Thingi10K\cite{zhou2016thingi10k}, and Toys4K \cite{stojanov2021using}.
Starting from raw 3D models, we perform mesh cleaning, connected-component filtering, watertightness validation, boolean merging, and scale normalization to obtain clean and consistent geometries. We further simplify overly complex surface meshes through remeshing \cite{wei2025neumanifold}, limiting the number of vertices to approximately 11K. Invalid samples, such as fragmented or non-watertight meshes, are automatically discarded during preprocessing. 

\subsection{Mesh to 2-Complex}
The mesh-to-complex conversion stage transforms cleaned surface meshes into 2-complexes. We apply a fast volumetric medial-axis-based skeletonization method \cite{huang2024vmas} to extract skeletal structures that preserve the intrinsic topology of each shape while removing redundant surface details.
We observe that a small number of vertices is sufficient to capture the essential topological structure of a shape. Therefore, we extract a 2-complex with up to 20 vertices for each shape. 

\begin{figure*}[htb]
  \centering
  \includegraphics[width=\linewidth]{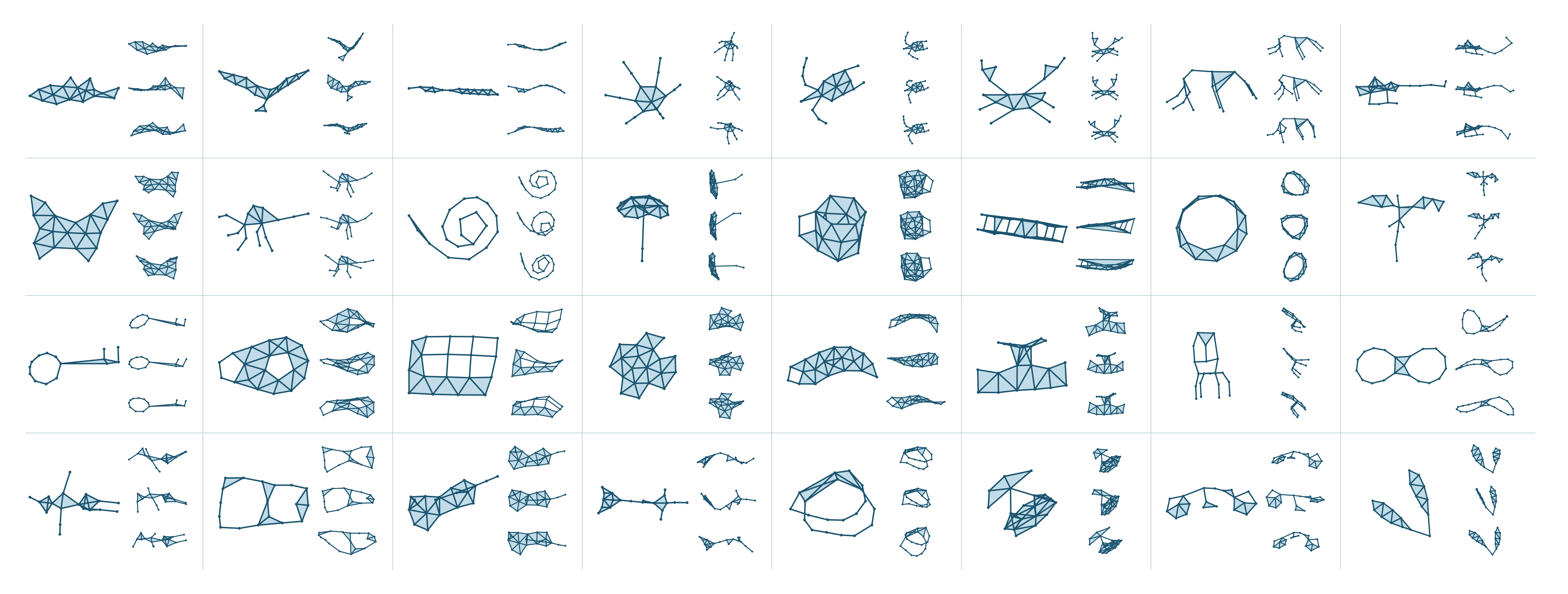}
  \caption{\textbf{Dataset.} Examples of 2-complexes and their corresponding affine transformations. The three insets on the right of each example show the periodic motion at three different time points.
}
  \label{fig:dataset}
\end{figure*}

\subsection{Motion Collection}
\label{sec:motion-collection}
We consider two locomotion tasks: straight-line locomotion and turning. Since freeform shapes lack a predefined forward direction, we define task rewards based on the object's pose and center-of-mass trajectory. For convenience, we formulate the objectives as losses, defined as the negative of the corresponding rewards. We detail the loss functions for each task below. For clarity, we summarize the notation used in the locomotion losses in Table~\ref{tab:locomotion_notation}.

\begin{table}[t]
\centering
\caption{Notation used in the locomotion objectives.}
\label{tab:locomotion_notation}
\begin{tabular}{cl}
\toprule
Symbol & Description \\
\midrule
$\Delta\bm{c}_i$ & Center-of-mass displacement over period $i$ \\
$\bm{Q}_i$ & Body-to-world rotation at period $i$ \\
$\bm{d}_w$ & Locomotion direction in the world frame \\
$\bm{d}_b$ & Forward direction in the body frame \\
$\bm{a}_b$ & Target turning axis in the body frame \\
$\bm{a}_w$ & Target turning axis in the world frame \\
$\bm{v}_i$ & Normalized center-of-mass velocity over period $i$ \\
$T$ & Motion period \\
$N$ & Number of periods \\
$\ell$ & Rest-shape bounding-box diagonal length \\
$\theta_i$ & Signed rotation about the target axis over period $i$ \\
\bottomrule
\end{tabular}
\end{table}

\paragraph{Straight-Line Locomotion.} Let \(\Delta\bm{c}_i\) denote the center-of-mass displacement over the \(i\)-th period, \(T\) the period duration, $N$ the total period number, and \(\ell\) the diagonal length of the rest-shape bounding box. We define the rollout direction as
$
\bm{d}_w
=
\frac{\sum_{i=1}^{N}\Delta\bm{c}_i}
{\left\|\sum_{i=1}^{N}\Delta\bm{c}_i\right\|},
$
and the normalized velocity of cycle $i$ as $\bm{v}_i=\Delta\bm{c}_i/(\ell T)$. The straight-swimming loss is
\begin{equation}
\mathcal{L}_{\mathrm{straight}}
=L_{\mathrm{progress}}+L_{\mathrm{lateral}}+L_{\mathrm{backward}}+L_{\mathrm{axis}},
\end{equation}
with
\begin{align}
L_{\mathrm{progress}}
&=-\frac{\left\|\sum_{i=1}^{N}\Delta\bm{c}_i\right\|}{N\ell T},
\notag\\
L_{\mathrm{lateral}}
&=\frac{1}{N}\sum_{i=1}^{N}
\left\|\bm{v}_i-(\bm{v}_i^\top\bm{d}_w)\bm{d}_w\right\|,
\notag\\
L_{\mathrm{backward}}
&=\frac{1}{N}\sum_{i=1}^{N}
\max\!\left(0,-\bm{v}_i^\top\bm{d}_w\right),
\notag\\
L_{\mathrm{axis}}
&=1-\left\|
\frac{1}{N}\sum_{i=1}^{N}\bm{Q}_i^\top\bm{d}_w
\right\|.
\label{eq:straight_losses}
\end{align}
Here, $\bm{Q}_i$ maps the material frame to the world frame. The objective rewards forward progress while penalizing lateral drift, backward motion, and changes in the body-frame swimming direction.

\paragraph{Turning.} We define the loss as a weighted sum of three terms:
\begin{equation}
\mathcal{L}_{\mathrm{turning}}=\gamma_1 L_{\mathrm{turn}}+\gamma_2 L_{\mathrm{balance}}+\gamma_3 L_{\mathrm{forward}},
\end{equation}
where we set $\gamma_1=\gamma_2=4/9$ and $\gamma_3=1/9$ in all experiments.
Let 
$
\bm{d}_b=\frac{\sum_{i=1}^{N}\bm{Q}_i^{\top}\Delta\bm{c}_i}
{\left\|\sum_{i=1}^{N}\bm{Q}_i^{\top}\Delta\bm{c}_i\right\|}
$ denote the body-forward direction estimated from the straight-swimming trajectory, and let $\bm{a}_b$ denote the body-frame rotation axis associated with the target turning direction. We fix this axis in the world frame using the initial orientation $\bm{Q}_{\mathrm{start}}$, such that $\bm{a}_w=\bm{Q}_{\mathrm{start}}\bm{a}_b$. The signed rotation about the target axis during cycle $i$ is
$
\theta_i=\bm{a}_w^\top\operatorname{rotvec}\left(\bm{Q}_{i+1}\bm{Q}_i^\top\right),
$
where $\operatorname{rotvec}(\cdot)$ converts the relative rotation into a rotation vector, and $\theta_i>0$ indicates rotation toward the target direction. The three terms are
\begin{align}
L_{\mathrm{turn}}
&=\frac{1}{N}\sum_{i=1}^{N}
\frac{1-\tanh\!\left(\kappa\theta_i/\theta_{\mathrm{sat}}\right)}{2},
\notag\\
L_{\mathrm{balance}}
&=\frac{1}{N}\sum_{i=1}^{N}
\frac{1-(\bm{Q}_{i+1}\bm{a}_b)^\top\bm{a}_w}{2},
\notag\\
L_{\mathrm{forward}}
&=\frac{1}{N}\sum_{i=1}^{N}
\frac{1}{2}\left(
1-\frac{\Delta\bm{c}_i^\top(\bm{Q}_i\bm{d}_b)}
{\|\Delta\bm{c}_i\|+\varepsilon}
\right).
\label{eq:turning_losses}
\end{align}
Here, $L_{\mathrm{turn}}$ rewards rotation toward the target direction, $L_{\mathrm{balance}}$ penalizes deviation of the body rotation axis from the prescribed axis, and $L_{\mathrm{forward}}$ encourages motion along the body-forward direction. We use $\kappa=\operatorname{atanh}(0.9)$, $\theta_{\mathrm{sat}}=5^\circ$ and  $\varepsilon=10^{-8}$.

\paragraph{CMA-ES Optimization.} For each shape, we select \(D=5\) displacement modes and parameterize each mode using \(S=2\) sinusoidal control signals. We empirically find this configuration sufficient for both straight locomotion and turning, resulting in a 21-dimensional control vector in the displacement-mode action space \(\mathcal{A}_d\). We then optimize the control parameters using CMA-ES and retain the best-performing solution. 
We run CMA-ES for 12 generations with a population size of 5 and a random seed of 42. CMA-ES searches over unconstrained variables  \(z_{i,j}^{s},z_{i,j}^{c}\), \(j=1,2\), to parameterize the sine and cosine coefficients. We first compute
\begin{equation}
r_i=
\sum_{j=1}^{2}
\sqrt{(z_{i,j}^{s})^2+(z_{i,j}^{c})^2},
\end{equation}
and map the unconstrained variables to bounded coefficients as
\begin{equation}
\beta_{i,j}^{s}
=
\sigma_i\frac{\tanh(r_i)}{r_i}z_{i,j}^{s},
\qquad
\beta_{i,j}^{c}
=
\sigma_i\frac{\tanh(r_i)}{r_i}z_{i,j}^{c},
\end{equation}
This parameterization naturally satisfies
$
\sum_{j=1}^{2}\sqrt{(\beta_{i,j}^{s})^2+(\beta_{i,j}^{c})^2}
=
\sigma_i\tanh(r_i)
<
\sigma_i
$
, thereby bounding the total amplitude of each mode as required in Eqs.~\eqref{eq:dm_action_space}.
When the motion period is optimized, we introduce an additional unconstrained variable \(z_\omega\) and map it to the angular frequency as
\begin{equation}
\omega=
\frac{\omega_{\min}+\omega_{\max}}{2}
+
\frac{\omega_{\max}-\omega_{\min}}{2}
\tanh(z_\omega),
\end{equation}
where
$
\omega_{\min}=\frac{2\pi}{1.4},\ \omega_{\max}=\frac{2\pi}{0.4}.
$
Each candidate is evaluated with a 10\,s simulation for straight-line locomotion or an 8\,s simulation for turning. The final optimized motion is the periodic affine transformation targets obtained using Eqs.~\eqref{eq:mode_to_displacement} and Eqs.~\eqref{eq:tet_rotation}--\eqref{eq:handle_translation} at a nominal frequency of 20 Hz, which will be linearly interpolated at each physics step during simulation. Examples of the 2-complexes and the motions from the dataset are visualized in Fig.~\ref{fig:dataset}.

\section{shape--motion Generation}
\label{sec: gen}
We formulate shape--motion co-design as a generative modeling problem that learns the joint distribution $P(\bm{X},\bm{q})$, where $\bm{X}$ denotes the 2-complex shape and $\bm{q}$ the corresponding motion. Since control is inherently coupled with shape through actuator placement, controllable degrees of freedom, and temporal dynamics, we factorize the joint distribution as $P(\bm{X},\bm{q})=P(\bm{X})P(\bm{q}\mid \bm{X})$.
Accordingly, we learn a shape generative model together with a shape-conditioned motion model. To further control generation quality, we introduce a normalized performance score $y$ derived from the task loss as a conditioning variable. The conditional joint distribution is factorized as $P(\bm{X},\bm{q}\mid y)=P(\bm{X}\mid y)P(\bm{q}\mid\bm{X},y)$.

\subsection{Shape Generation via Autoregressive Modeling}
\paragraph{Autoregressive Model} We first introduce the autoregressive model used to generate 2-complex shapes. In general, an autoregressive model factorizes the joint distribution of high-dimensional data $\bm{x}$ as $P(\bm{x}) = P(x_1,\ldots,x_n) \allowbreak= \prod_{i=1}^{n}P(x_i\mid x_1,\ldots,x_{i-1}).$
This factorization decomposes a complex joint distribution into a sequence of conditional predictions, allowing each $x_i$ to depend explicitly on the previously generated ones. This is particularly suitable for 2-complexes, where vertices, edges, and faces are subject to strong connectivity constraints. Autoregressive generation can therefore model these structural dependencies directly while progressively constructing the complex.

\paragraph{2-Complex Tokenizer} The sequence corresponding to a 2-complex can be obtained by reversing a mesh simplification process, sequentially splitting vertices and adding topological connections \cite{lei2025armesh}. A vertex-split operator takes the form
\path|{"vsid": 0, "midpoint": true, "offset": [1.2, 0.7, 2.5], "topo": [1, 2, 5, 3, 3, 4, 6, 7]}|,
which records the index of the vertex to be split, the splitting type, the relative position of the new vertex, and the corresponding topological change. Each offset component is encoded using the 16-bit floating-point (FP16) format, requiring two bytes.
Given a complete 2-complex, our tokenizer outputs a sequence of vertex-split tokens $\bm{x}=(x_{1,1},\ldots,x_{1,s_1},\ldots,x_{H,1},\ldots,x_{H,s_H}),$
where \(H\) is the total number of vertex splits and \(s_i\) is the number of FP16 values used to encode the \(i\)-th split.
More implementation details can be found in \citet{lei2025armesh}. A sequentially generated 2-complex example is provided in Fig.~\ref{fig:method}.

\begingroup
\setlength{\columnsep}{4pt}
\setlength{\intextsep}{6pt}
\begin{wrapfigure}{r}{0.3\columnwidth}
    \centering
    \includegraphics[width=\linewidth]{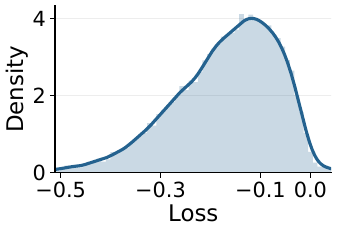}
\end{wrapfigure}
\paragraph{Performance Encoder}
We condition shape generation on task performance using a prefix token for each task. As shown by the loss distribution for straight-line swimming in the figure on the right, training losses exhibit a long-tailed distribution. To account for this, we convert training losses into empirical quantiles independently for each task. Specifically, we sort the training losses and assign evenly spaced quantile values between 0 and 1, with lower quantiles indicating better performance, and use linear interpolation to obtain a continuous mapping from loss values to quantiles. A shared MLP encodes the resulting quantiles, while a learned null embedding is used for missing or masked conditions. During training, we randomly mask observed performance conditions to enable classifier-free guidance.
\par
\endgroup

\subsection{Motion Generation via Flow Matching}
To improve robustness and preserve structural correspondence with the 2-complex, we generate motions in the affine-transformation space rather than in the displacement-mode coefficient space. Specifically, each handle is associated with a periodic temporal sequence of affine transformations, establishing a direct correspondence between the generated motion and the underlying 2-complex structure. The resulting representation is continuous, high-dimensional, and temporally structured, making it well suited for conditional flow matching.

\paragraph{Flow Matching} Let $\bm{q}_1 \sim P_{\mathrm{data}}(\bm{q}\mid X)$ denote a motion sample from the dataset and $\bm{q}_0 \sim p_0$ a sample from a simple base distribution. We define a linear probability path $\bm{q}_t=(1-t)\bm{q}_0+t\bm{q}_1$, where $t\sim\mathcal{U}(0,1)$, and train a shape-conditioned vector field $\bm{v}_\theta$ by
\begin{equation}
\mathcal{L}_{\mathrm{FM}}
=
\mathbb{E}\left[
\left\|
\bm{v}_\theta(\bm{q}_t,t\mid X)
-
(\bm{q}_1-\bm{q}_0)
\right\|_2^2
\right].
\end{equation}
At inference time, we sample $\bm{q}_0\sim p_0$ and integrate $d\bm{q}_t/dt=\bm{v}_\theta(\bm{q}_t,t\mid X)$ from $t=0$ to $1$ to obtain the generated motion \cite{lipman2023flow}. In our formulation, $q\in\mathcal{A}_a$ is the affine transformation assigned to each handle of the 2-complex $\bm{X}$. 
For notational simplicity, we omit the task and performance conditions from the flow-matching formulation.

\begin{figure}[!htbp]
  \centering
  \includegraphics[width=\linewidth]{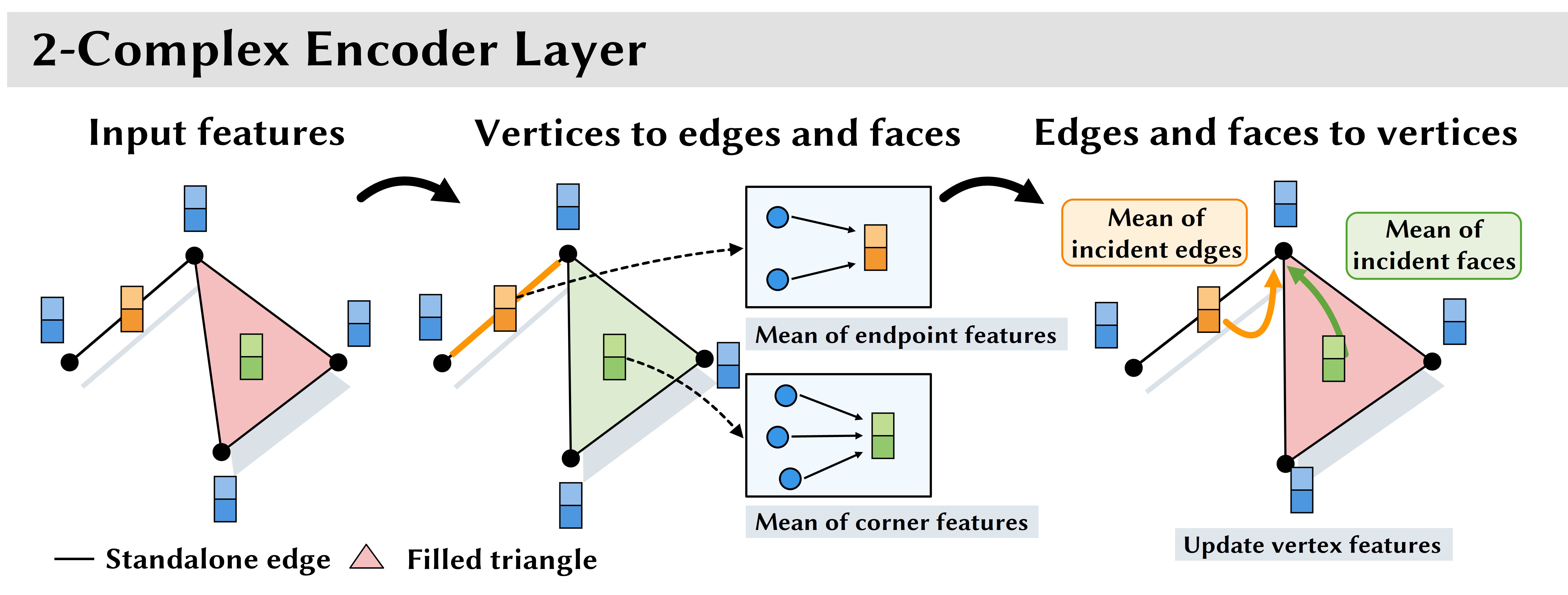}
  \caption{At each layer, vertex, edge, and face features are updated in two stages. First, each edge and face aggregates features from its incident vertices. The updated edge and face features are then aggregated at their incident vertices to update the vertex features.}
  \label{fig:complex-encoder}
\end{figure}

\paragraph{2-Complex Encoder} Existing message-passing architectures are not specifically designed for 2-complexes, which require explicitly modeling relationships among vertices, edges, and faces. In particular, a filled triangular face and a cycle of three edges share the same edge connectivity but represent distinct shapes. We therefore design a message-passing network that treats all three element types explicitly.
We initialize vertex features with their 3D coordinates, edge features with their midpoints and lengths, and face features with their centroids and areas. Separate MLPs map these geometric attributes to initial features for each element type.
At each message-passing layer, vertex features are first aggregated to incident edges and faces by mean pooling:
\begin{equation}
\bar{\bm h}_e
=
\frac{1}{2}
\sum_{v\in\mathcal V(e)} \bm h_v,
\qquad
\bar{\bm h}_f
=
\frac{1}{3}
\sum_{v\in\mathcal V(f)} \bm h_v.
\end{equation}
The edge and face features are then updated with residual MLPs:
\begin{equation}
\bm h'_e
=
\bm h_e
+
\operatorname{MLP}_e([\bm h_e,\bar{\bm h}_e]),
\qquad
\bm h'_f
=
\bm h_f
+
\operatorname{MLP}_f([\bm h_f,\bar{\bm h}_f]).
\end{equation}
The updated edge and face features are averaged back to each incident vertex, followed by a residual vertex update and layer normalization:
\begin{equation}
\bm h'_v
=
\operatorname{LN}\!\left(
\bm h_v
+
\operatorname{MLP}_v
\left[
\bm h_v,\,
\operatorname{Mean}_{e\in\mathcal E(v)}\bm h'_e,\,
\operatorname{Mean}_{f\in\mathcal F(v)}\bm h'_f
\right]
\right),
\end{equation}
where empty neighborhoods contribute zero vectors. Here, $\mathcal V(e)$ and $\mathcal V(f)$ denote the vertices incident to edge $e$ and face $f$, while $\mathcal E(v)$ and $\mathcal F(v)$ denote the edges and faces incident to vertex $v$. Since affine transformations are defined on vertices, we omit edge-to-edge and edge-to-face message passing. Fig.~\ref{fig:complex-encoder} visualizes the massage-passing process.

After $L$ message-passing layers, the encoder assigns each control handle $h$ a geometry feature $\bm g_h = \bm h_{v_h}^{(L)},$ where $v_h$ is the corresponding 2-complex vertex. This feature is shared across all motion frames and combined with the current affine transformation and a phase embedding to form the flow-transformer input:
$$
\bm{z}_{\tau,h} =\operatorname{Linear}(\bm{q}_{\tau,h})+\bm{g}_h+\operatorname{PhaseEmb}(\tau).
$$
Here, $\bm{q}_{\tau,h}=[\bm A-\bm I\mid\bm b]$ is the current 12-dimensional affine representation of handle $h$ at frame $\tau$ in the flow state, and $\operatorname{PhaseEmb}(\tau)$ encodes the time phase within the motion cycle. The resulting frame-handle tokens are jointly processed by the flow transformer to model temporal and cross-handle dependencies. We condition motion generation on the target performance and task by modulating each flow transformer block with adaptive layer normalization (AdaLN).

\paragraph{Inference Overview.} At inference time, given a target locomotion task and desired performance condition, our framework first generates a 2-complex shape $\bm{X}$ using the autoregressive shape model. The generated 2-complex, together with the target task and performance condition, then serves as input to the conditional flow-matching model, which generates the corresponding periodic motion $\bm{q}$ in the affine-transformation space. The final output is a compatible shape--motion pair $(\bm{X},\bm{q})$.

\section{Evaluation}\label{sec:results}
\subsection{Implementation Details}

\paragraph{Simulation} 
We simulate the deformable body in a reduced affine LBS space following \citet{benchekroun2024actuators}. The reduced coordinates are defined by the affine transformations of the 2-complex handles, which drive the full volumetric deformation through LBS. Contact is modeled with a square-root regularization of Coulomb friction \cite{wriggers2006computational}, while the normal load is fixed to its value from the previous accepted substep as in \cite{Li2020IPC}. For fluid-structure interaction, we build upon the framework of \citet{hu2025learning} and use a highly parallel Lattice Boltzmann Method (LBM) for fluid simulation. 

\paragraph{Locomotion Tasks}
To demonstrate the generality of our pipeline, we consider both underwater and terrestrial locomotion. For underwater locomotion, we collect straight-swimming motions and turning motions in four directions: up, down, left, and right. For terrestrial locomotion, we collect straight motion and left/right turns, both using the loss function as defined in Sec.~\ref{sec:motion-collection}. Since stable turning requires a reliable forward axis, we collect turning data only for shapes that can already achieve effective straight locomotion. Specifically, we require the straight-swimming speed to be at least \(0.3\) body lengths per second.

\paragraph{Training} 
We adopt an 8-layer Transformer with a hidden width of 768 for 2-complex generation. Following \citet{lei2025armesh}, we employ Byte Pair Encoding (BPE) for token compression, resulting in a vocabulary size of 14,621, and train the model with a weight decay of 0.05.  The action generator comprises an 8-layer decoder-only Transformer with a width of 512, together with an 8-layer body Transformer encoder using 8 attention heads. We pretrain the 2-complex generator for 15 GPU hours and the action generator for 51 GPU hours on NVIDIA RTX 4090 GPUs.

\subsection{Shape Representation}
\label{sec:shape-rep}
In this section, we show that our 2-complex shape representation is valid, diverse, efficient, and well-suited for soft-body locomotion.
Our baselines include two soft-robot co-design methods, DiffAqua \cite{ma2021diffaqua} and DiffuseBot \cite{wang2023diffusebot}, as well as two general-purpose 3D generative models, Hunyuan3D-2.1 \cite{zhao2025hunyuan3d} and TRELLIS \cite{xiang2025structured}. DiffAqua constructs a differentiable shape space by interpolating between predefined designs using Wasserstein barycenters. DiffuseBot builds on a pretrained point-cloud diffusion model (Point-E) to generate task-oriented shapes.

\begin{figure}[!htpb]
  \centering
  \includegraphics[width=\linewidth]{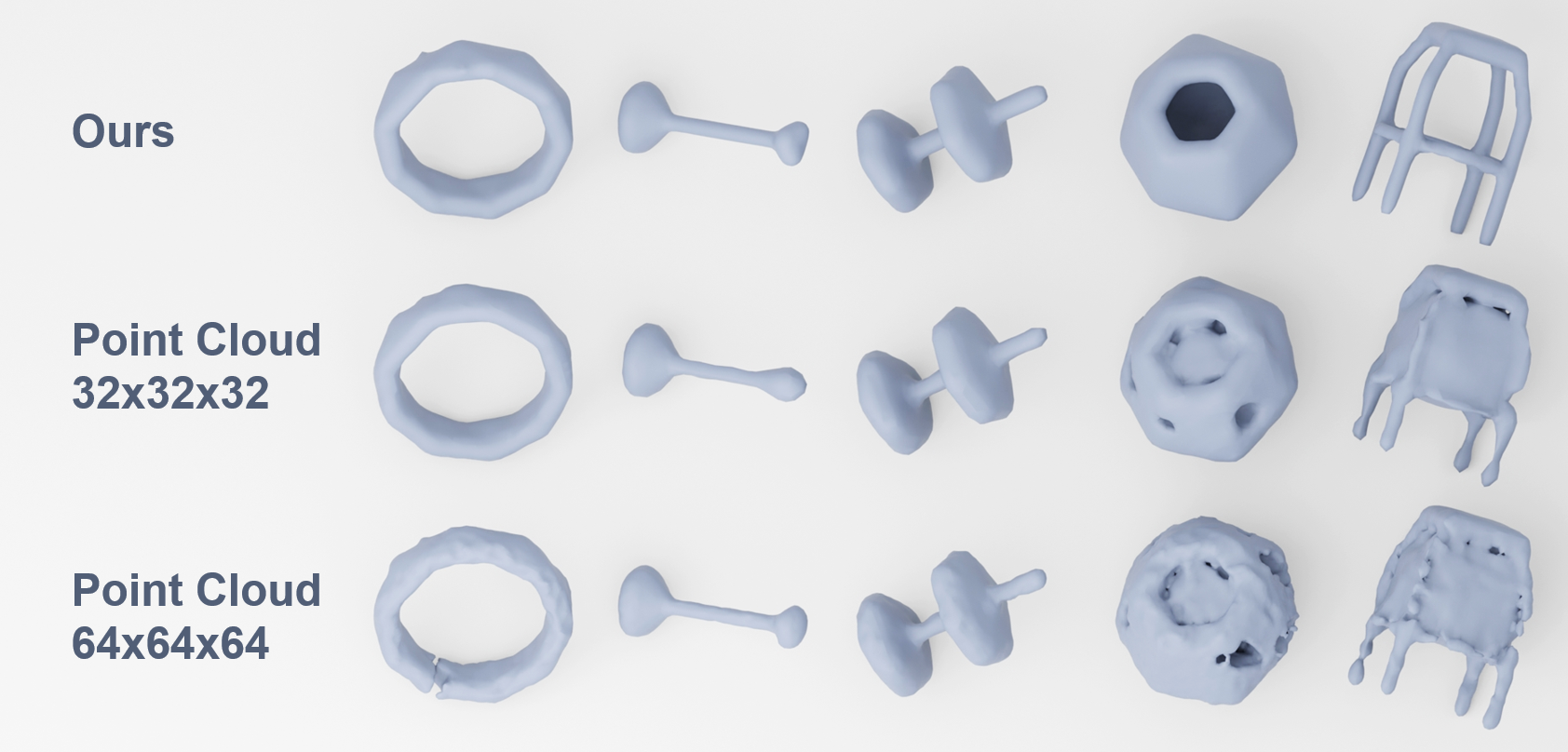}
  \caption{\textbf{Mesh connectivity comparison.} Comparison of our generated surface meshes with meshes reconstructed from DiffuseBot point clouds at two different resolutions.}
  \label{fig:pointcloud}
\end{figure}

\paragraph{Connectivity}
We compare our 2-complex shape representation with the point cloud representation used in DiffuseBot. We select five shapes from our dataset, uniformly sample 1,024 surface points, and reconstruct meshes using the method of \citet{peng2021shape}, as adopted in DiffuseBot. We evaluate at two reconstruction resolutions, $32^3$ and $64^3$. Fig. \ref{fig:pointcloud} shows that point cloud representations struggle with complicated topology which can lead to fragmentation and disconnected components, whereas our 2-complex representation preserves topological structure more faithfully.

\begingroup
\setlength{\columnsep}{4pt}
\setlength{\intextsep}{6pt}
\begin{wraptable}{r}{4.0cm}
\vspace{-3mm}
\centering
\footnotesize
\setlength{\tabcolsep}{3.5pt}
\begin{tabular}{@{}lcc@{}}
\toprule
Method &
\shortstack{APD$\uparrow$\\[-1pt]\scriptsize $(\times10^{-3})$} &
\shortstack{STD$\uparrow$\\[-1pt]\scriptsize $(\times10^{-3})$} \\
\midrule
DiffAqua & 3.640 & 2.360 \\
Ours     & 22.75 & 22.11 \\
\bottomrule
\end{tabular}
\vspace{-2mm}
\end{wraptable}
\paragraph{Diversity}
DiffAqua's shape diversity is constrained by both its voxel-based representation and its interpolation-based sampling strategy, which explores the space between 12 predefined base shapes using Wasserstein distance. In contrast, our 2-complex representation supports a broader range of geometric and topological structures, while our generative model enables sampling beyond interpolation among a fixed set of base shapes.
For comparison, we sample 1,000 shapes from the 12 base shapes using Wasserstein interpolation, following DiffAqua, and generate another 1,000 shapes using our model. Both sets are normalized to a bounding box with a maximum length of 1. Since DiffAqua does not require a training dataset, we evaluate shape diversity using the Average Pairwise Distance (APD) and the standard deviation (STD) of Chamfer Distance. The results in the table on the right show that our approach produces substantially more diverse shapes, benefiting from both the expressive 2-complex representation and the generative sampling strategy.
\par
\endgroup

\paragraph{Efficiency}
We compare the generation efficiency with the SDF- and voxel-based representations proposed by Hunyuan3D-2.1 \cite{zhao2025hunyuan3d} and TRELLIS \cite{xiang2025structured}.  
Since both models achieve better generation quality with image conditioning than with text conditioning, we use a text-to-image model \cite{labs2025flux1kontextflowmatching} to generate input images, followed by image-to-3D reconstruction.
We used an LLM to generate text prompts for diverse candidate
soft-robot geometries, drawing inspiration from biological forms,
everyday objects, and geometric surfaces. Examples include ``a shuriken shape with 4 curved thick blades, an auger or screw shape with a single thick continuous blade'' and ``a simple flounder fish shape''.
We further post-process the generated shapes by merging disconnected components, remeshing, and tetrahedralizing before simulation. Evaluation metrics include simulation validity, defined as the fraction of generated shapes that remain simulation-ready after post-processing, 
as well as inference speed, post-processing speed and the average token count. Tab.~\ref{tab:efficiency} shows that our method achieves the highest validity, the shortest token sequences, and up to \(34\times\) faster inference and \(11\times\) faster post-processing. These results demonstrate the efficiency of the 2-complex representation and its suitability for physics simulation.

\begin{table}[H]
\caption{Generation efficiency comparison. Valid denotes the percentage of simulation-ready shapes; inference and post-processing times are reported in seconds.}
\label{tab:efficiency}
\vspace{-3mm}
\centering
\footnotesize 
\begin{tabular}{lcccc}
\toprule
Methods &
  Valid (\%) $\uparrow$ &
  Inference (s) $\downarrow$ &
  Post Processing (s) $\downarrow$ &
  Tokens \\ \midrule
Hunyuan3D-2.1 & 91 & 38.18 & 72.35 & 3072 \\
TRELLIS & 83 & 33.37 & 16.75 & 20000 \\
Ours & \textbf{100.00} & \textbf{1.11} & \textbf{6.43} & 158 \\ \bottomrule
\end{tabular}
\end{table}

\begin{figure}[!htbp]
\centering
\includegraphics[width=\linewidth]{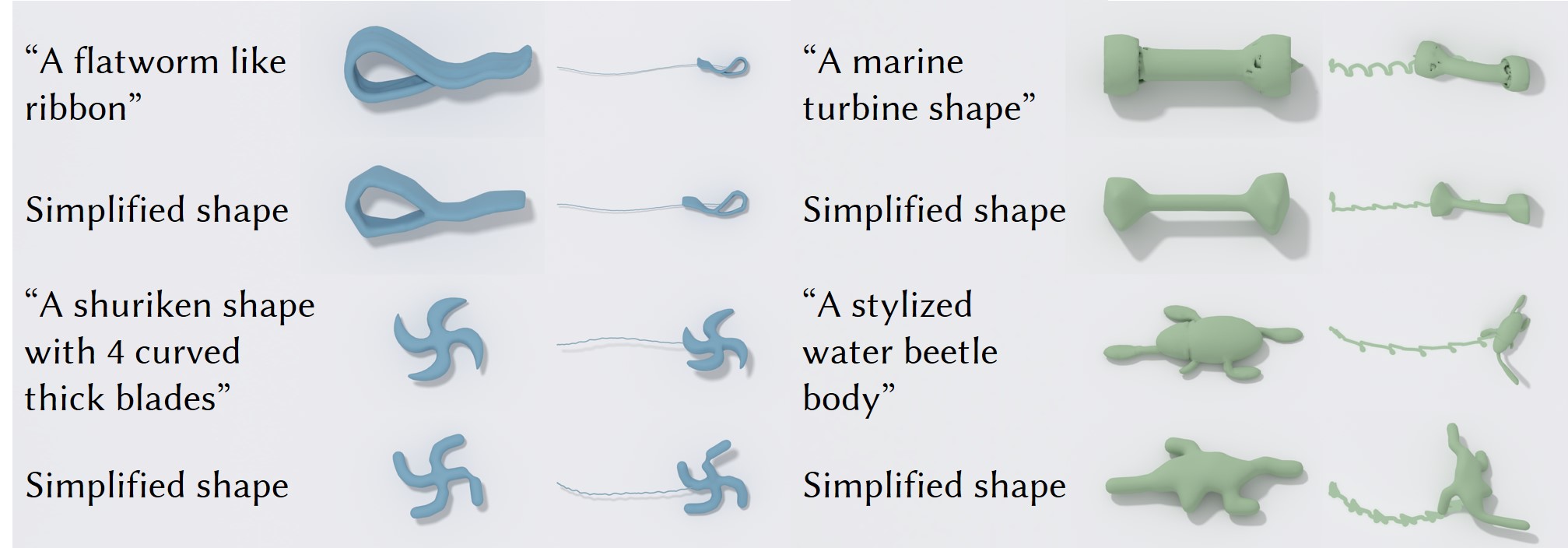}
\caption{Blue denotes swimming tasks and green denotes terrestrial straight-line locomotion. For each example, the text prompt, rest shape, and motion trajectory are shown from left to right. The simplified shape directly reuses the affine motion of the original shape and produces a similar trajectory.
}
\label{fig:simplified}
\end{figure}

\paragraph{Shape simplification}
To evaluate the effect of replacing detailed meshes with 2-complex representations on locomotion performance, we select 19 shapes generated by Hunyuan3D-2.1, extract their 2-complex skeletons, and reconstruct them into simplified surface meshes. 
We first optimize motions on the original shapes using CMA-ES, obtaining the affine-transformation actions and corresponding rewards. We then transfer these actions directly to the simplified shapes. 
Additionally, we fine-tune the affine actions while limiting the relative mass-weighted RMS deviations in target deformations to \(25\%\).
Fig. \ref{fig:simplified} shows two examples from the swimming task and two from terrestrial locomotion. 
As shown in Tab.~\ref{tab:affine_transfer}, direct transfer preserves up to \(69\%\) of the original speed, while fine-tuning increases this value to \(88\%\), indicating that the effect of shape simplification on motion performance is manageable. The larger reward degradation under direct transfer mainly arises from the strong penalty on curved trajectories; after fine-tuning, up to \(90\%\) of the original reward is recovered.

\begin{table}[!htbp]
\centering
\caption{\textbf{Shape simplification test.} Straight locomotion performance under affine motion transfer and constrained fine-tuning. Results are averaged over the 19 shapes. Parentheses indicate ratios to the optimized-original mean.}
\label{tab:affine_transfer}
\footnotesize
\begin{tabular}{llcc}
\toprule
Environment & Method &
Speed (Rel. Perf.) $\uparrow$ &
Reward $\uparrow$ \\
\midrule
Land & Optimized original & 0.2233 (100\%) & 0.1876 \\
Land & Direct transfer    & 0.1437 (64.4\%)      & -0.0512  \\
Land & Fine-tuned         & 0.1969 (88.1\%)      & 0.1690 \\
\midrule
swim & Optimized original & 0.2726 (100\%) & 0.2122 \\
swim & Direct transfer    & 0.1882 (69.0\%)       & 0.0085 \\
swim & Fine-tuned         & 0.2334 (85.6\%)       & 0.1872  \\
\bottomrule
\end{tabular}
\end{table}

\subsection{Motion Representation}
\label{sec: motion rep}
In this section, we demonstrate that the displacement-mode action space supports effective motion optimization for data collection, while the affine-transformation action space enables robust motion generation.

\paragraph{Effectiveness}
We compare our displacement-mode motion representation with those of DiffuseBot and DiffAqua. We first consider the muscle-fiber control space of DiffuseBot, which clusters tetrahedral-mesh vertices and applies PCA to each cluster to determine a principal direction for contraction and extension. For a fair comparison, we use five clusters to match our five displacement modes. We evaluate both representations on straight-swimming tasks across 100 shapes, optimizing periodic controls  using CMA-ES under identical settings. As shown in Tab.~\ref{tab:baseline}, our displacement-mode action space achieves approximately \(14.6\times\) higher reward, suggesting that cluster-based muscle fibers cannot effectively represent the large bending and twisting deformations required for efficient swimming.

We further compare with DiffAqua's motion representation and optimization using given base shapes in the swimming task. A direct comparison is challenging because the two methods differ substantially in both goal and formulation. DiffAqua performs expensive optimization within an interpolated space of predefined shapes and muscle motions to obtain a single high-performance design, whereas our method rapidly generates diverse shape--motion pairs using 2-complexes and affine transformations. We therefore report indicative rather than strictly controlled performance statistics. We select six generated shapes with strong straight-swimming capabilities, including ring-shaped, cylindrical, bowl-shaped, and fountain-like structures. DiffAqua takes approximately one hour to optimize a single motion and reports a maximum speed of \(0.148\) body lengths per second. In comparison, our method generates each pair in \(8\) seconds, and the resulting motions exceed \(0.3\) body lengths per second. Despite differences in simulation settings, these results suggest that our control representation and generative framework can efficiently produce effective motions across diverse shapes.

\begin{figure}[H]
  \centering
  \includegraphics[width=\linewidth]{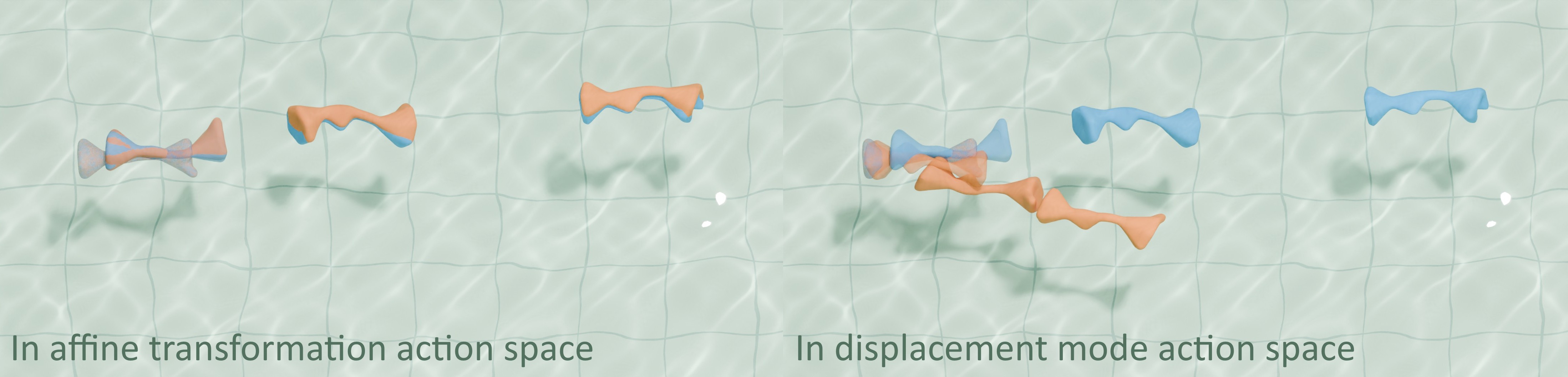}
  \caption{\textbf{Robustness test.} Blue and orange denote tetrahedral meshes generated from the original and slightly perturbed 2-complexes, respectively. Three keyframes are overlaid. Affine-transformation control produces nearly identical trajectories across the two tetrahedralizations, whereas displacement-mode control leads to divergent trajectories.}
  \label{fig:sensitivity}
\end{figure}

\paragraph{Robustness}
To motivate the use of two complementary action spaces, we demonstrate that affine-transformation controls are more robust than displacement-mode controls during generation. Displacement modes can be unstable for symmetric or slender shapes, where nearly degenerate eigenvalues and eigenvector sign ambiguity make the modes sensitive to minor geometric perturbations. We illustrate this sensitivity with a simple counterexample. We encode a 2-complex \(\bm{X}\) and decode it as \(\bm{X}'\), whose relative difference from \(\bm{X}\) is on the order of \(10^{-10}\). We then independently tetrahedralize \(\bm{X}\) and \(\bm{X}'\), introducing slight randomness through tetrahedralization, and simulate them using the same control represented in the two action spaces. As shown in Fig.~\ref{fig:sensitivity}, displacement-mode control produces clearly divergent trajectories because the third mode flips sign after reconstruction. In contrast, affine-transformation control yields nearly identical trajectories. This experiment shows that displacement modes, while well suited for efficient motion collection, are less robust in the generation pipeline. We therefore combine them with affine transformations as complementary action spaces.

\subsection{Generation Results}
In this section, we evaluate the quality and generalization of our generative models. We first present diverse shape and motion generation results, followed by comparisons with baseline methods and evaluations of generalization to unseen shapes and motions.

\paragraph{Shape and Motion Generation}

We first evaluate the quality and diversity of generated shapes using standard generative metrics. For surface meshes, we report MMD$\downarrow$ and JSD$\downarrow$ for distributional fidelity, COV$\uparrow$ for diversity \cite{achlioptas2018learning}, and 1-NNA (closer to 0.5 is better) for train-test indistinguishability \cite{yang2019pointflow}. For 2-complexes, we report Novel$\uparrow$ and Unique$\uparrow$ rates to measure the proportions of unseen and non-duplicate samples. We evaluate 1,000 unconditionally generated shapes against 1,000 randomly sampled reference shapes, using 1,024 sampled points per shape for surface-based metrics.
For Novel and Unique, we identify duplicate 2-complexes using Weisfeiler--Lehman graph hashing based on 8-bit quantized vertex coordinates and vertex and face adjacency graphs. Our method achieves an MMD ($\times 100$) of 0.44, COV of 49.7\%, 1-NNA of 0.51, JSD ($\times 100$) of 0.91, Novel of 99.7\%, and Unique of 98.9\%, demonstrating generation quality comparable to methods that similarly adopt compact shape representations, such as AutoBrep \cite{u2025autobrep} and ARMesh \cite{lei2025armesh}.

\begin{figure*}[htb]
  \centering
  \includegraphics[width=\linewidth]{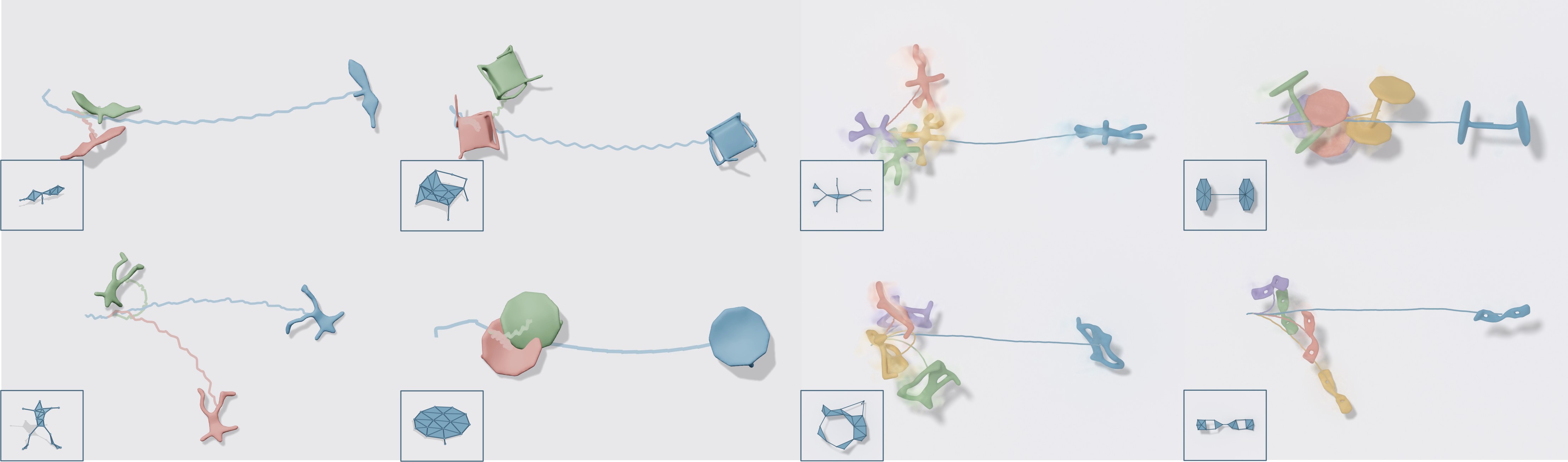}
  \caption{\textbf{Generated straight and turning motions.} Terrestrial and swimming examples are shown on the left and right, respectively. Blue denotes straight-line locomotion over \(10\,\mathrm{s}\), while the other colors denote turning over \(8\,\mathrm{s}\). Each example overlays multiple frames and the center-of-mass trajectory, with an inset showing the corresponding 2-complex. We refer readers to the accompanying video for the full motion sequences.}
  \label{fig:generation}
\end{figure*}

We visualize the generated shapes and their corresponding motions for both swimming and terrestrial locomotion in Fig.~\ref{fig:generation}. 
Interestingly, the results reveal distinct structural patterns across environments. Many terrestrial shapes exhibit protruding, limb-like structures that support contact-based locomotion. Swimming shapes are often more symmetric and sheet-like, making them suitable for paddling motions. We refer readers to the accompanying video for the full motion sequences.

\paragraph{Baselines}
Following the qualitative visualization of generated straight-line and turning motions, we quantitatively evaluate the task performance of generated shape--motion pairs against several baselines. We compare against Hunyuan3D-2.1 and TRELLIS + motion optimization as shape-generation baselines, using the shapes described in Sec.~\ref{sec:shape-rep}. We also include the given shape + DiffuseBot control baseline analyzed in Sec.~\ref{sec: motion rep}. Since its full model is not open-source, we compare only with its clustering-based muscle-fiber control method and evaluate on our generated shapes. The locomotion performance of these three baselines is evaluated using random motions and motions optimized with CMA-ES for 12 generations per shape.

We further assess how our shape and action representations facilitate learning a joint distribution of high-performance shape--motion pairs by comparing them against three ablated variants. The first replaces shapes generated with the condition of straight-line locomotion reward $> 0.3$ with shapes randomly sampled from the dataset. The second replaces deterministic shape encoding with VAE compression and FSQ-based encoding \cite{mentzer2024finite}. The third removes the affine-transformation action space and controls motion using displacement modes. The locomotion performance of these three ablated variants is evaluated using generated motions and CMA-ES optimized motions.

For each method, we sample 100 shapes and report the mean reward. For reference, under perfectly straight locomotion, a reward of \(0.3\) corresponds to traveling \(0.3\) body lengths per second.
As shown in Tab.~\ref{tab:baseline}, our method achieves the highest reward with generated controls and the smallest gap relative to CMA-ES optimization. This suggests that our 1\,s rapid generation can be an alternative to costly per-instance optimization.
Compared with general 3D generative models such as Hunyuan3D-2.1 and TRELLIS, which do not account for locomotion performance, we achieve up to $2.4\times$ higher straight-line swimming reward, indicating that our generated shapes are well suited for locomotion tasks.
Moreover, conditioning generation on high performance substantially improves the reward over randomly sampling shapes, showing that the performance condition effectively guides the learned distribution.
Finally, the variants without explicit geometry encoding or affine actions fail to achieve rewards comparable to those of our full framework. This further demonstrates the effectiveness of our shape and action representations within the generative co-design framework.
Together, these results suggest that our model learns to generate both effective shapes and their corresponding motions for locomotion tasks.

\begin{table*}[!t]   
    \centering                    
    \caption{\textbf{Quantitative performance against baselines and ablations on swimming and terrestrial locomotion tasks.}
    Rand. denotes rewards obtained using randomly sampled motions for methods without motion generation, whereas Gen.       
    denotes rewards of motions produced by the generative framework.                       
    Optimized denotes rewards after CMA-ES optimization.              
    Gap is the relative difference from the optimized reward, computed as $100(R_{\mathrm{opt}} - R_{\mathrm{rand/gen}}) /  
    R_{\mathrm{opt}}$.           
    Values are reported as mean $\pm$ standard deviation.}     
    \label{tab:baseline}         
    \footnotesize           
    \begin{tabular*}{\textwidth}{@{\extracolsep{\fill}}lcccccc@{}}          
    \toprule                       
    \multirow{2}{*}{Methods} & \multicolumn{3}{c}{Straight Swimming} & \multicolumn{3}{c}{Terrestrial Locomotion} \\        
    \cmidrule(lr){2-4} \cmidrule(lr){5-7}                   
     & Rand. / Gen. $\uparrow$ & Optimized $\uparrow$ & Gap (\%) $\downarrow$ & Rand. / Gen. $\uparrow$ & Optimized         
     $\uparrow$ & Gap (\%) $\downarrow$ \\     
    \midrule                
    Hunyuan3D-2.1 + postprocessing & $-0.048 \pm 0.192$ & $0.113 \pm 0.116$ & 142.6 & $-0.009 \pm 0.150$ & $0.162 \pm 0.150$
    & 105.7 \\              
    TRELLIS + postprocessing       & $-0.037 \pm 0.177$ & $0.105 \pm 0.103$ & 135.6 & $-0.054 \pm 0.173$ & $0.073 \pm 0.177$
    & 174.0 \\            
    DiffuseBot + given shape       & $-0.007 \pm 0.034$ & $0.020 \pm 0.017$ & 136.3 & $0.024 \pm 0.034$  & $0.080 \pm 0.069$
    & 69.8  \\                
    \midrule 
    Random Shape                   & $-0.026 \pm 0.192$ & $0.167 \pm 0.097$ & 115.4 & $0.071 \pm 0.137$  & $0.262 \pm 0.305$
    & 72.8  \\
    Ours w/o explicit geometry     & $0.136 \pm 0.160$  & $0.246 \pm 0.109$ & 44.7  & $0.029 \pm 0.279$  & $0.403 \pm 0.254$
    & 92.9  \\                    
    Ours w/o affine action         & $0.053 \pm 0.259$  & $0.264 \pm 0.103$ & 79.8  & $0.037 \pm 0.472$  & $0.367 \pm 0.192$
    & 90.0  \\                        
    Ours                           & \textbf{0.271 $\pm$ 0.102} & \textbf{0.292 $\pm$ 0.083} & \textbf{7.2} & \textbf{0.365 
    $\pm$ 0.176} & \textbf{0.446 $\pm$ 0.175} & \textbf{18.2} \\    
    \bottomrule                   
    \end{tabular*}         
\end{table*}    

\paragraph{Generalization}
We evaluate generalization on 50 unseen shapes in each of the terrestrial and underwater environments. For each environment, we sample 50 shapes from the generative model and randomly perturb their geometry and topology by adding or removing vertices, edges, and faces, as well as displacing vertices. These perturbations alter the shapes' scale, proportions, genus, and connectivity. We then evaluate the edited shapes on the straight-locomotion task.
For each shape, we compare the generated motion against a random control and a motion optimized by CMA-ES. As shown in Tab. \ref{tab:generalization}, the generated motions outperform random controls across both environments in terms of locomotion speed and reward, reaching 91.3\% of the optimized median speed in terrestrial locomotion. These results demonstrate that our motion generation model generalizes well to unseen geometric and topological variations.

\begin{table}[!htbp]
\centering
\caption{Comparison of generated, random, and optimized motions for terrestrial and swimming locomotion. Values in parentheses indicate performance relative to the optimized result, normalized to $100\%$.}
\label{tab:generalization}
\footnotesize
\begin{tabular}{llcc}
\toprule
Env. & Method &
Median Speed (Rel. Perf.) $\uparrow$ &
Median Reward (Rel. Perf.) $\uparrow$ \\
\midrule
Land & Generated  & 0.12422 (91.3\%)  & 0.04797 (44.6\%) \\
Land & Random     & 0.07707 (56.6\%)  & 0.02491 (23.2\%) \\
Land & Optimized  & 0.13611 (100\%)   & 0.10750 (100\%) \\
\midrule
Swim & Generated  & 0.11740 (57.1\%)  & 0.04274 (28.1\%) \\
Swim & Random     & 0.11011 (53.6\%)  & 0.00728 (4.8\%) \\
Swim & Optimized  & 0.20553 (100\%)   & 0.15209 (100\%) \\
\bottomrule
\end{tabular}
\end{table}

\section{Applications}

\subsection{Interactive Design}
\begin{figure}[!htp]
  \centering
  \includegraphics[width=\linewidth]{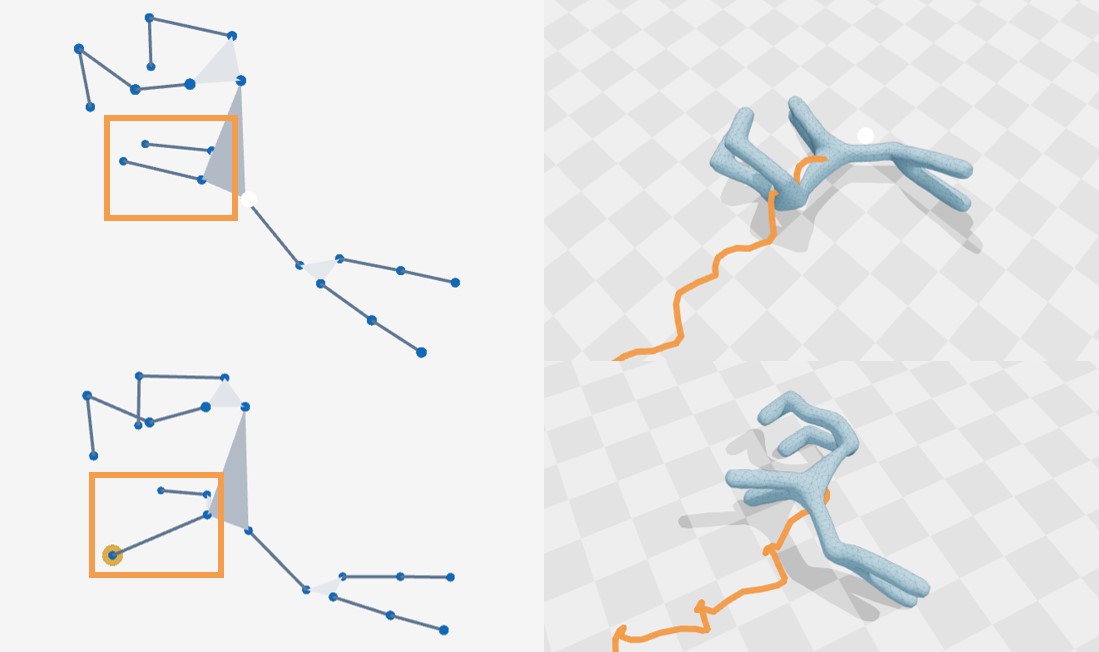}
  \caption{\textbf{Interactive design.} Top: a generated 2-complex and its simulated motion, conditioned on a performance quantile of \(0.33\). Bottom: the edited shape with separated front legs, highlighted by the orange box, and the resimulated motion. This interactive preview runs at \(26\) fps.
}
  \label{fig:interactive}
\end{figure}

Optimization-based interactive design typically consists of two stages. First, the user specifies an initial shape and a task objective, such as the desired direction of motion. The design system then performs optimization and rapidly returns feedback \cite{megaro2015interactive}. Generative design replaces per-instance iterative optimization with direct
generation at inference time. Prior work has explored this framework for
static structures and assemblies \cite{pun2025brickgpt, giannone2023aligning}. For dynamic systems, it additionally generates motions compatible with each shape. One example is the shape--motion co-design for dual-arm rigid robots \cite{ha2026transformer}.
We extend this fully generative interactive design framework to soft robots. Whenever the user modifies the 2-complex structure, such as by adding or removing a face, our model regenerates the corresponding action in about 0.5\,s and produces a plausible trajectory. The interface supports both shape-only and joint shape--motion generation, with adjustable sampling parameters including the random seed, temperature, and top-\(k\). Fig.~\ref{fig:interactive} illustrates our interactive design interface. 
The interface also enables interactive shape editing by adding or removing vertices, edges, and triangular faces, or modifying vertex positions. Compared with optimization-based methods, our approach further accelerates interactive design by eliminating the need for time-consuming optimization, enabling rapid iteration and exploration throughout the design process. 

\subsection{Navigation with Generated Motion Primitives}

\begin{figure*}[htb]
  \centering
  \includegraphics[width=\linewidth]{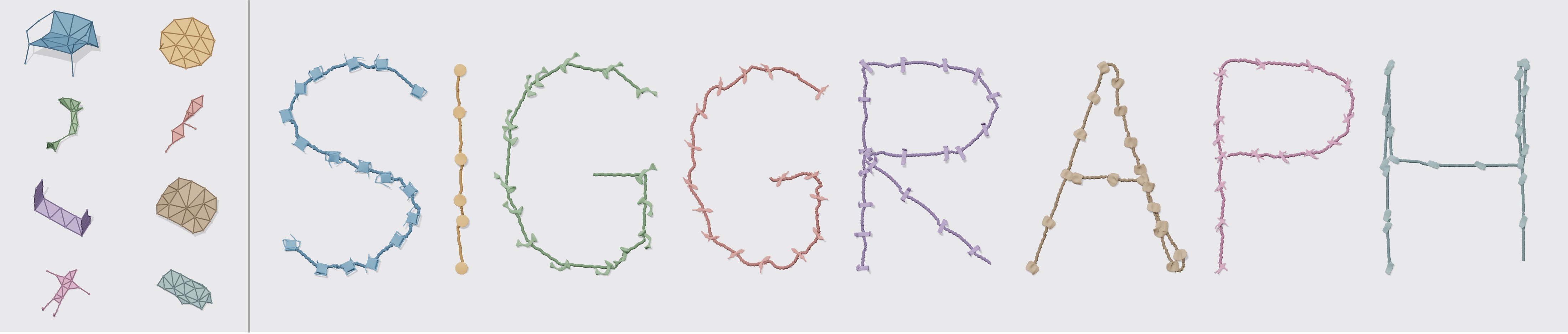}
  \caption{\textbf{Terrestrial Navigation.} Left: 2-complex configurations of eight different terrestrial robots. Right: each robot follows target points sampled along the letter strokes, tracing the complete letter with its motion trajectory.}
  \label{fig:sigg}
\end{figure*}

To support more sophisticated locomotion tasks, we combine the generated primitives for straight-line locomotion and turning with high-level planning to form a closed-loop control system. This hierarchical approach is well suited to generative models, which can produce diverse, task-specific motion primitives that can be flexibly composed for complex navigation tasks. Compared with training a single RL controller for arbitrary-direction locomotion, our approach avoids costly policy training while enabling online planning at real-time simulation rates, facilitating rapid exploration of shape and motion spaces.
The planner is described as follows. At each step, the target point is projected into the body material frame, and a motion primitive is selected according to the target direction. If the target deviates from the forward axis by more than $10^\circ$, the corresponding turning primitive is executed; otherwise, the robot continues straight. When switching between motion primitives, we smoothly blend their affine transformation targets to avoid abrupt transitions.
Despite its simplicity, this planner enables point-chasing tasks in both underwater and terrestrial environments.

\begin{figure*}[!htpb]
  \centering
  \includegraphics[width=\linewidth]{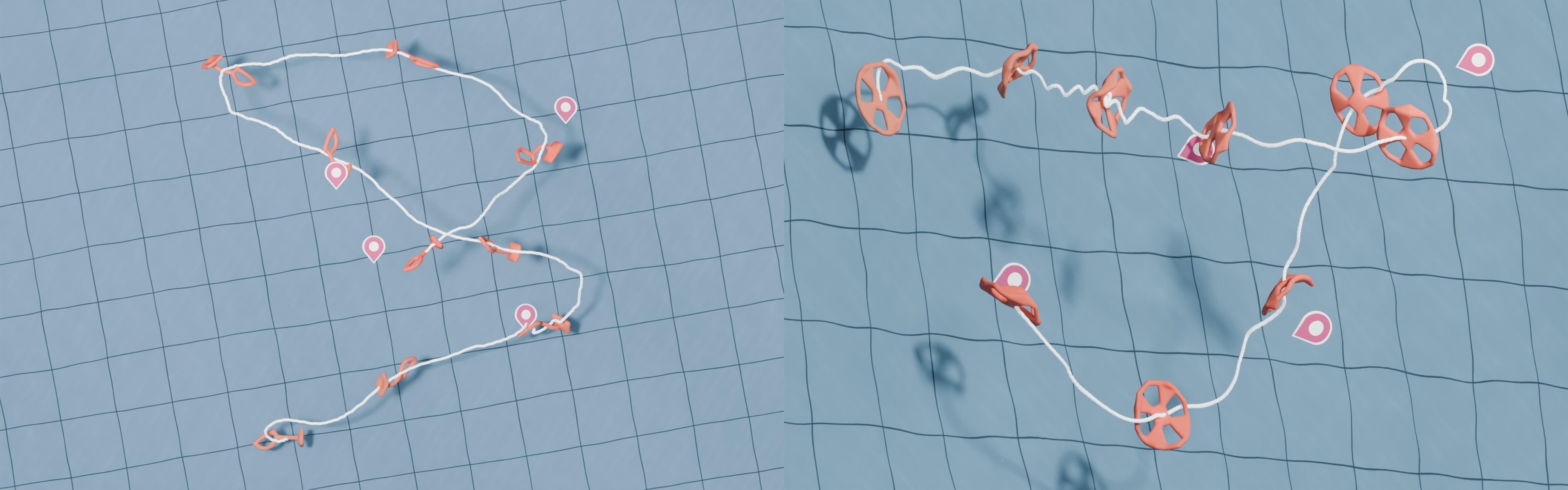}
  \caption{\textbf{Swimming Navigation.} Red markers indicate randomly generated target points, which the swimmer reaches sequentially using the high-level motion-primitive planner.
}
  \label{fig:navigation}
\end{figure*}

For terrestrial locomotion, we select eight generated shapes with distinct geometries and assign each shape to trace one letter of ``SIGGRAPH'' through its trajectory. 
For the swimming task, we sequentially sample four target points in 3D space, spaced approximately five body lengths apart, and require the swimmer to reach them one by one. The resulting behaviors are shown in Figs.~\ref{fig:sigg} and ~\ref{fig:navigation}.

We further conduct an experiment across diverse locomotion scenarios to demonstrate the benefits of generating task-specific shape--motion pairs. As illustrated in Fig. ~\ref{fig:teaser}, we designed a vertically oriented water tank environment featuring five distinct tracks: (1) the orange track requires navigating a maze with closely spaced turns, demanding precise steering control; (2) the purple track contains a large obstacle that leaves only a narrow passage, requiring a slender body; (3) the pink track includes four 180-degree turns, necessitating sharp, large-angle turning capabilities; (4) the blue track has a block wedged in the channel, requiring the swimmer to generate substantial forward thrust; and (5) the black L-shaped track—the longest of the five—demands rapid traversal without overshooting into the wall. By adjusting the performance condition, our model generates diverse robots that successfully complete the tasks. For instance, the blue vase-shaped swimmer generates strong propulsion by expelling water from its internal cavity to push the block, whereas the purple swimmer leverages its slender form to pass through the narrow gap. These findings confirm that the diverse designs produced by our model significantly enhance adaptability across varied environments.

\subsection{Fabrication}
As noted in prior work \cite{youssef2022underwater}, fabricating unconventional soft robots remains difficult. Pneumatic designs require carefully engineered cavities, whereas tendon-driven designs rely on the manual selection and placement of tendons. Incorporating these actuators also complicates the calibration of physical parameters, such as Young’s modulus, making them difficult to match in simulation. For crawling robots, accurately reproducing contact surfaces and static friction further widens the sim-to-real gap. Swimming robots additionally require precise density control, making fabrication even more demanding.
We therefore perform a preliminary physical demonstration using the simpler and more mature fabrication pipeline of articulated rigid robots. We use the generated geometry and deformation sequence as targets and manually design an articulated mechanism that approximates the soft-body motion and qualitatively reproduces the desired locomotion. Specifically, we use GPT-6 Astra to automatically partition each candidate shape into rigid links and retarget the soft-body deformation sequence to the resulting articulated mechanism. This experiment demonstrates the potential of our computational results to inform real-world robot design.

\begin{figure}[!htp]
  \centering
  \includegraphics[width=\linewidth]{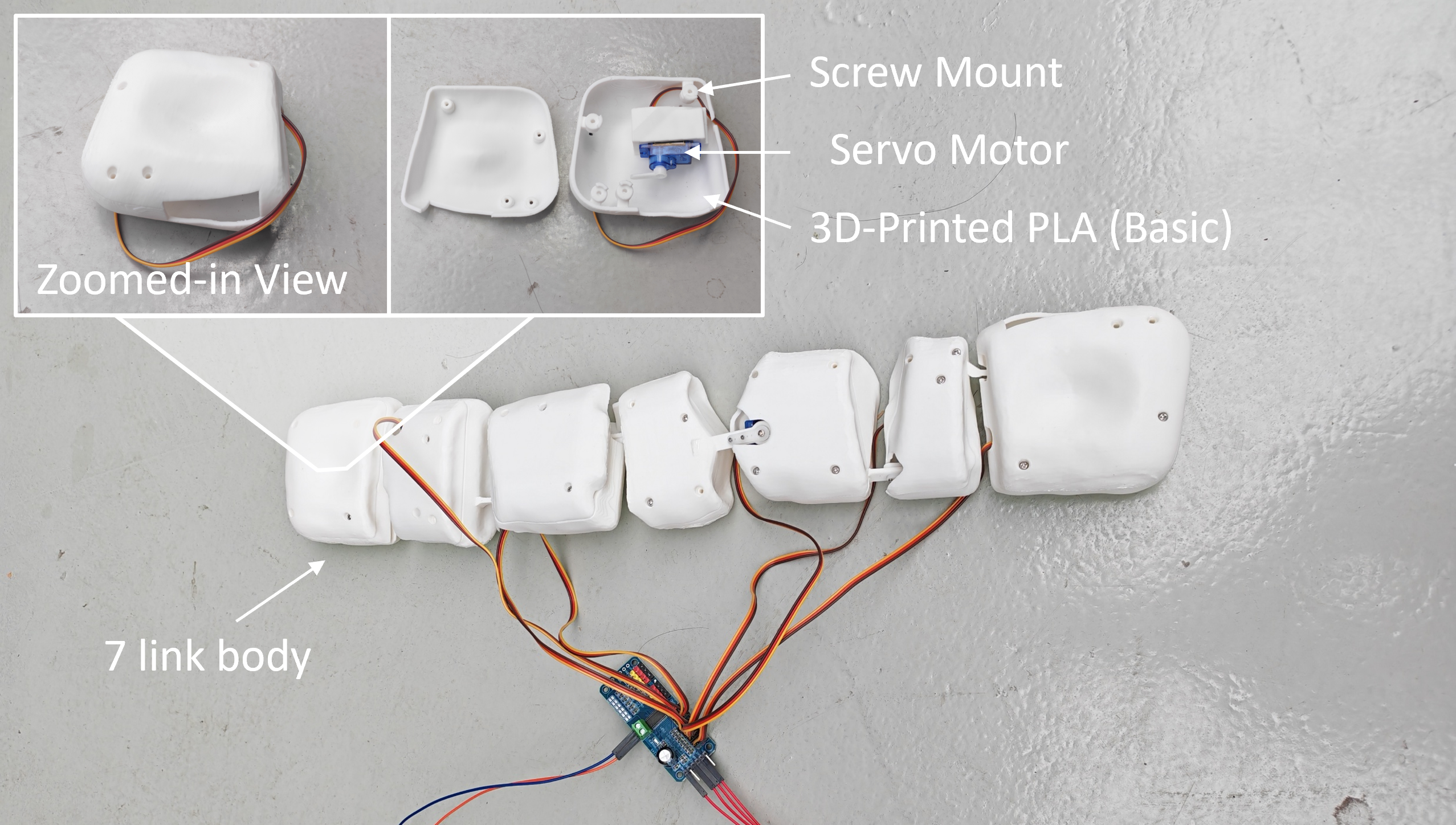}
  \caption{\textbf{Seven-link articulated structure.} The zoomed-in views show a single link with its shell assembled and opened, revealing the internal servo mount. The two shell halves are secured with screws.}
  \label{fig:fab1}
\end{figure}

We fabricate the robots using 3D-printed rigid links connected and actuated by servos. Each link consists of two 2-mm-thick shells secured by side-mounted screw bosses, with a rectangular servo mount inside. Adjacent links are connected through protruding 3D-printed components attached to the servo horns. We use PLA Basic as the printing material, 180-degree SG90 servos for actuation, and a 16-channel servo controller driven by an Arduino Nano and an external power supply. The assembled robot structure is shown in Fig.~\ref{fig:fab1}.

\begin{figure*}[!htp]
  \centering
  \includegraphics[width=\linewidth]{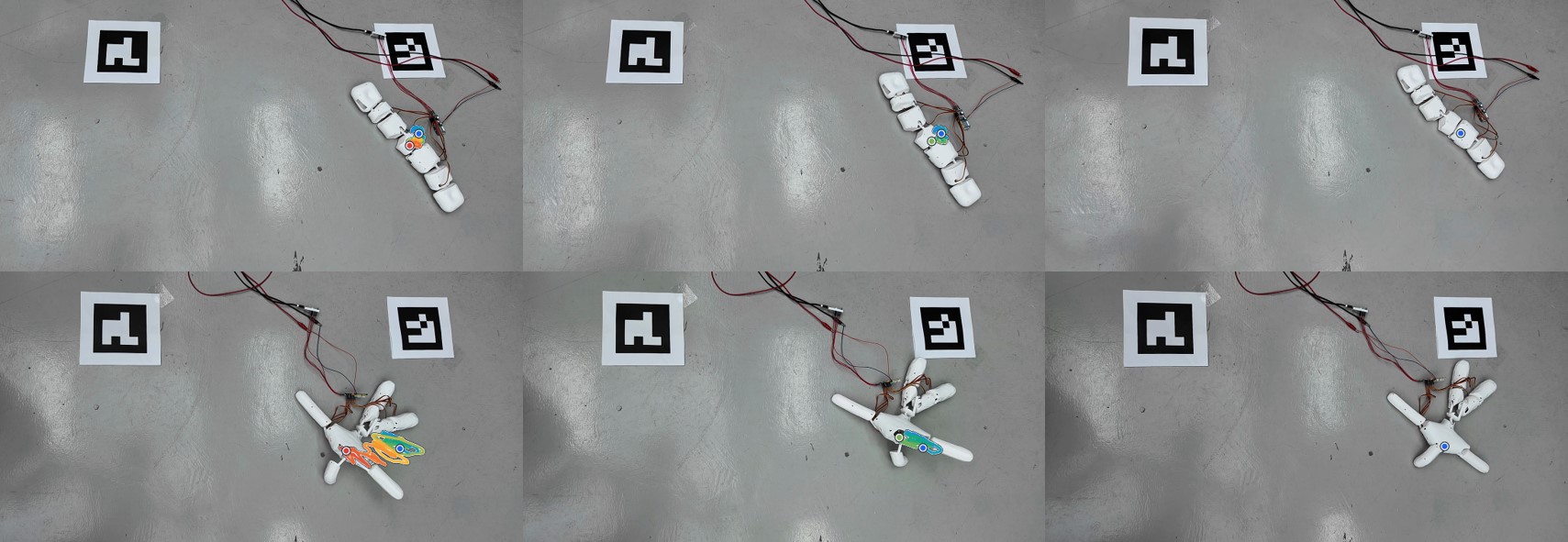}
  \caption{Each row shows the 30-second motion trajectory of one robot driven by random periodic control signals. From right to left, the snapshots show the initial frame, an intermediate frame, and the final frame.}
  \label{fig:fab2}
\end{figure*}

\begin{figure*}[!htp]
  \centering
  \includegraphics[width=\linewidth]{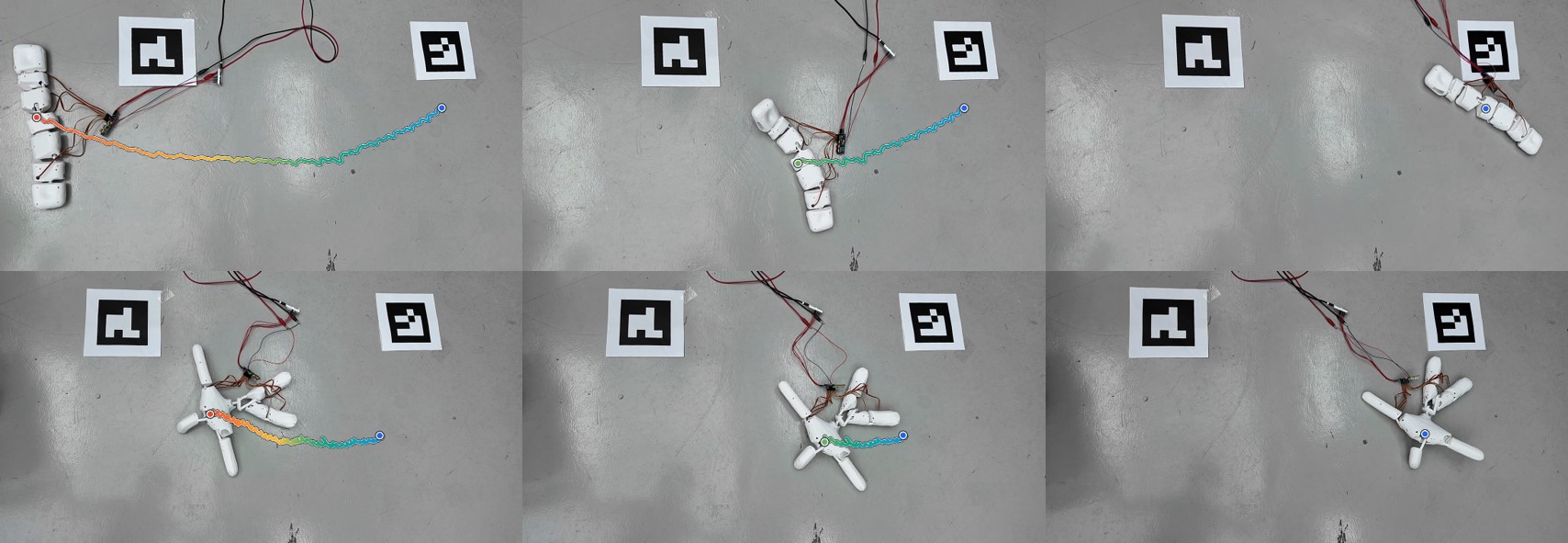}
  \caption{Each row shows the 30-second trajectory of one physical robot driven by a motion transferred from its generated soft-robot counterpart. From right to left, the snapshots show the initial frame, an intermediate frame, and the final frame.}
  \label{fig:fab3}
\end{figure*}

We validate our fabrication pipeline using two generated designs—an elongated body and a humanoid shape—together with their corresponding straight-line motions. The retargeted motions are applied as open-loop control signals. To assess whether they preserve the desired locomotion behavior, Fig.~\ref{fig:fab2} and Fig.~\ref{fig:fab3} compare the \(30\)-second trajectories produced by generated controls and random periodic controls. Both robots exhibit clear directional locomotion under generated controls, whereas random controls produce mostly stationary, oscillatory motion.
Admittedly, these articulated rigid-body experiments remain different from physical soft-robot experiments. In particular, twisting and large-amplitude bending are difficult to reproduce with articulated mechanisms, resulting in smaller motion amplitudes and lower speeds than in simulation. Nevertheless, the physical robots qualitatively reproduce the generated motion patterns and trajectories, demonstrating that the generated motions can be transferred to physical systems and provide useful guidance for robot design and fabrication.

\section{Conclusions}\label{sec:conclusions}

This work presents a generative co-design framework of shapes and motions for soft-body locomotion. At its core, we introduce a 2-complex-based shape representation that compactly captures diverse topologies while enabling generation at interactive rates. We further develop complementary displacement-mode and affine-transformation action spaces for efficient optimization and robust motion generation. Building on these representations, we construct a structurally aligned shape--motion generation pipeline with performance conditioning across multiple locomotion tasks. Our results demonstrate the feasibility of generative co-design for dynamic locomotion. Compared with optimization-based approaches, our framework produces effective candidates substantially faster while increasing design diversity, enabling more complex downstream navigation tasks.

Several limitations remain. First, although the 2-complex representation captures diverse topologies, its expressiveness is limited by the fixed geometric parameters of individual primitives, such as their radii. Future work could incorporate continuous parameters into the generative framework. For example, some B-rep generation methods jointly model discrete boundary structures and continuous surface parameters \cite{xu2024brepgen, u2025autobrep}.
Second, our current control framework primarily targets locomotion over flat terrain and does not explicitly handle stairs or other obstacles. Closed-loop reinforcement learning could address this limitation, but training policies across a large number of shapes would be computationally expensive. A promising alternative is to learn a richer library of motion primitives and use a deliberative high-level planner to sequence them, potentially with an LLM agent for scene understanding and primitive selection.
Finally, because current fabrication technologies provide limited support for arbitrary soft-robot shapes, we use an articulated rigid-body approximation for physical validation. Future work could incorporate fabrication constraints into shape generation and further reduce the sim-to-real gap for physical soft robots.

\bibliographystyle{ACM-Reference-Format}
\bibliography{ref}

\clearpage

\end{document}